\documentclass[letterpaper,journal]{IEEEtran}
\usepackage{amssymb}
\usepackage{amsmath,amsfonts}
\usepackage{amsthm}
\usepackage{algorithmic}
\usepackage{color}
\usepackage{algorithm}
\usepackage{multirow}
\usepackage{mathrsfs}
\usepackage{array}
\usepackage{textcomp}
\usepackage{stfloats}
\usepackage{float}
\usepackage{booktabs}
\usepackage{verbatim}
\usepackage{url}
\usepackage{graphicx}
\usepackage{subfigure}
\usepackage{cite}
\begin{document}

\title{ISAC for AI: Sensing Scheduling for Training-Efficient Data Distributions in Federated Learning}

\author{Lai Jiang,~\IEEEmembership{Student Member,~IEEE,} Kaitao Meng,~\IEEEmembership{Senior Member,~IEEE,} and Christos Masouros,~\IEEEmembership{Fellow,~IEEE}
        

\thanks{Lai Jiang and Christos Masouros are with the Department of Electronic and Electrical Engineering, University College London, London, U.K. (emails: \{lai.jiang.22, c.masouros\}$@$ucl.ac.uk). 

Kaitao Meng is with the Department of Electrical and Electronic Engineering, The University of Manchester, Manchester M13 9PL, U.K. (email: kaitao.meng$@$manchester.ac.uk).}}

\IEEEpubid{0000--0000/00\$00.00~\copyright~2021 IEEE}

\maketitle

\newtheorem{lemma}{\bf Lemma}
\newtheorem{remark}{\bf Remark}
\newtheorem{Pro}{\bf Proposition}
\newtheorem{theorem}{\bf Theorem}
\newtheorem{Assum}{\bf Assumption}
\newtheorem{Cor}{\bf Corollary}

\begin{abstract}
In this paper, we study a scenario where devices acquire their local training data by sensing the targets in heterogeneous environments and upload model updates over wireless channels. 
We propose a heterogeneity-aware scheduling policy (HASP) for federated learning (FL) in integrated sensing and communication (ISAC) systems. Prior studies on ISAC-enabled FL have primarily focused on the volume or quality of the sensed data. 
However, the class composition of the sensed data itself will shape each device’s local label distribution, which will impact the learning efficiency. We exploit this connection to actively control the label heterogeneity across devices through sensing scheduling and resource allocation. 
To capture the effect of the sensing schedule on learning, we quantify the label-distribution deviation of each device by the earth mover’s distance (EMD) between its local label distribution and the class-balanced reference. 
On this basis, we derive a convergence bound of the ISAC-enabled FL framework. The bound depends explicitly on the data-weighted EMD across devices and the volume of sensed data, both of which are direct functions of the sensing schedule in each round. Through this we establish an explicit and tractable relationship between the sensing schedule and the convergence of FL.
We then formulate a joint optimization problem for the sensing schedule, beamforming, and bandwidth allocation under the physical-layer constraints, and solve it using a penalty-based successive convex approximation (SCA) algorithm combined with Dinkelbach’s method.
Numerical results on the FMNIST and CIFAR-10 datasets show that HASP steers the sensed data towards a balanced label composition. Compared with the baselines that maximize the data volume or prioritize communication performance, HASP achieves up to $6\%$ higher test accuracy and converges up to $40\%$ faster.

\end{abstract}


\section{Introduction}

\IEEEpubidadjcol
The rapid progress of artificial intelligence (AI) has been driven by deep neural networks (DNNs) trained on massive datasets, and an increasing share of these data is now generated at the network edge by vehicles, unmanned aerial vehicles (UAVs) and Internet-of-Things devices \cite{yang2020artificial, letaief2021edge}. 
Integrated sensing and communication (ISAC) \cite{liu2022integrated, liu2020joint} marks a key milestone in enabling wireless networks to provide the dynamic local data for native AI capabilities as well as for training sensing models in physical AI applications such as autonomous driving.
Uploading the raw data to a central server for training is often infeasible, owing to the limited wireless bandwidth and privacy concerns. Federated learning (FL) addresses this problem by keeping the data on the devices. Each device trains a local model on its own data and exchanges only the model parameters with a central server \cite{mcmahan2017communication}. This allows the devices to collaboratively train a shared model without revealing their data and makes FL a key paradigm for edge AI.

\IEEEpubidadjcol
When FL is deployed over wireless networks, the exchange of model parameters is constrained by the limited spectrum, transmit power and energy of the devices. Considerable research effort has focused on the joint design of learning and communication, including device selection, bandwidth and power allocation \cite{chen2020joint, yang2020energy, wan2021convergence, lin2025federated, qin2021federated, cao2021optimized}. 
Beyond the communication bottleneck, the performance of FL is fundamentally limited by the statistical heterogeneity of the data across devices \cite{zhao2018federated, zhao2021federated}. 
Devices operating in different environments may encounter different target classes or observe them with different frequencies, so a given class may account for different proportions of the local training data across devices. This label-distribution skew gives rise to non-independent and identically distributed (non-IID) local data even when observations are independent.
Local updates therefore tend to favor the dominant classes at each device, which can cause the aggregated update to deviate from the global descent direction, a phenomenon known as \textit{client drift} \cite{karimireddy2020scaffold}. This drift slows down the convergence and degrades the test accuracy of the global model relative to an IID setting \cite{mcmahan2017communication, zhao2018federated, ye2023heterogeneous}.
Several studies have addressed this issue at the algorithm level. For instance, FedProx \cite{li2020federated} regularizes the local updates toward the global model through a proximal term, while SCAFFOLD \cite{karimireddy2020scaffold} corrects the local gradients with control variates to counteract the client drift. FedNova \cite{wang2021novel} instead normalizes the local updates so as to remove the objective inconsistency caused by heterogeneous local computation. Another line of work shares a small amount of globally distributed data among the devices to reduce the divergence \cite{zhao2018federated}. However, while these works are effective in alleviating the impact of heterogeneity, all of them take the local datasets as given and only mitigate the consequences of data heterogeneity.

\IEEEpubidadjcol
In many edge-AI applications, the training data are not stored in advance but acquired in real time. 
Among the available sensing modalities, wireless sensing \cite{liu2022integrated, ma2019wifi}, in which a device transmits radio signals and extracts information about the surrounding targets from the echoes, is particularly attractive for edge devices, since it reuses the radio-frequency hardware already available for communication.
For instance, vehicles, UAVs and roadside units sense their surroundings to obtain samples of the objects of interest, while the same devices upload their local models over the wireless link. Sensing and communication thus compete for the same spectrum and hardware, which has motivated the use of ISAC, where a single dual-functional waveform is used both to illuminate the targets and to carry the data \cite{Hua10086626, liu2021cramer, meng2024cooperative1}. 
Building on this capability, recent works have integrated sensing into the FL process \cite{liu2022toward, hu2025differentially, du2025flisc, jiang2026}. A task-oriented integration of sensing, computation and communication is studied in \cite{liu2022toward} for human motion recognition, where the resources are allocated so as to maximize the total number of samples sensed over the training process. In \cite{hu2025differentially}, the devices sense data and upload their models in a time-division manner. The device selection, the time split between sensing and uploading, and the power allocation are jointly optimized to minimize a convergence bound under differential privacy. The integrated sensing, communication and computation (ISCC) framework of \cite{du2025flisc} optimizes the beamforming together with the sensing and communication durations of the devices to maximize the amount of sensed data under the sensing and transmission requirements. 
A recent work \cite{jiang2026} further accounts for the quality of the sensed data through the sensing signal-to-noise ratio (SNR) and characterizes its joint effect with the dataset size and the upload reliability on convergence.
Despite their different system settings, these works characterize the sensed data only by their volume \cite{liu2022toward, hu2025differentially, du2025flisc} or quality \cite{jiang2026}. Specifically, the devices are encouraged to acquire as many samples as possible on the premise that more data are always beneficial to learning \cite{hestness2017deep}. 
Target selection, and hence the class composition of each local dataset, is either fixed in advance or decided by physical-layer criteria such as the sensing SNR, so that the label distribution of each device is a by-product of the resource allocation rather than a design objective. 
As noted above, this composition is precisely what determines the label heterogeneity across devices and the convergence of FL, yet the use of sensing scheduling to shape it, and to guide the resource allocation accordingly, has received limited attention in ISAC-enabled FL.

The above observation reveals an opportunity that is unique to ISAC-enabled FL. Since the local datasets are acquired through sensing rather than given in advance, the label heterogeneity, which is treated as an intrinsic and uncontrollable property of the data in conventional FL \cite{zhao2018federated, zhao2021federated}, becomes a quantity that can be shaped through the sensing schedule. This introduces a new dimension to the resource allocation problem in ISAC-enabled FL, as the sensing resources should be allocated not only to acquire a sufficient amount of high-quality data \cite{du2025flisc, jiang2026}, but also to govern the composition of the acquired data to improve learning performance. Exploiting this degree of freedom, however, is non-trivial for two reasons.
(i) The devices keep sensing throughout the training, so the local datasets grow and their label distributions evolve from round to round. Both the local objectives and the global objective are therefore time-varying. Conventional convergence analyses that assume fixed local datasets do not directly apply to this setting. An analytical characterization that links the sensing schedule to the label heterogeneity, and in turn to the convergence behavior, is required.
Sensing and model uploads compete for the limited transmit power and bandwidth budgets. For example, collecting samples from an underrepresented class may require a device to direct more power toward a distant target. With less power available for the upload, the device may need more bandwidth to transmit the model on time. Therefore, the sensing schedule is tightly coupled with beamforming and bandwidth allocation.
To exploit this degree of freedom while addressing the above challenges, this paper proposes a heterogeneity-aware ISAC-enabled FL framework, in which a heterogeneity-aware scheduling policy (HASP) and the network resources are jointly optimized to control the label distribution of the sensed data. The optimization is guided by a convergence bound that explicitly links the sensing decisions to the label-distribution deviation and the size of the accumulated local datasets, so that the learning impact of data acquisition directly informs the physical-layer resource allocation.
To the best of our knowledge, this is the first study to actively control the label distribution of training data via sensing scheduling and to optimize the network resources in light of the resulting label-distribution deviation. The main contributions of this paper are summarized as follows.
\begin{itemize}
    \item We establish an ISAC-enabled FL framework in which the training data of each device are acquired by sensing the targets of different classes. The data heterogeneity across devices is thus determined by the sensing schedule, and the sensing, communication and training processes are coupled through the shared ISAC signal and network resources. Their end goal is not the sensing or communication performance itself but the overall learning efficiency of the FL network.
    \item To tackle the time-varying learning objective caused by the evolving local datasets, we adopt the class-conditional loss function to obtain a global objective which remains invariant across rounds. We quantify the label-distribution deviation, which governs the heterogeneity across devices, by an earth mover’s distance (EMD)-type metric. On this basis, we derive a convergence bound that depends explicitly on the sensing schedule through both the label deviation and the volume of sensed data. 
    \item We formulate a per-round optimization of the sensing schedule, beamforming and bandwidth allocation that minimizes the derived bound under the physical-layer constraints. The resulting mixed-integer fractional program is solved in polynomial time by a penalty-based SCA algorithm with Dinkelbach’s method.
\end{itemize}
Simulation results on FMNIST and CIFAR-10 show that HASP effectively controls the label distribution of the sensed data. As a result, HASP achieves up to $6\%$ higher test accuracy than the baselines and converges up to $40\%$ faster. Moreover, increasing the number of local training steps from $5$ to $20$ reduces the final training loss by $30\%$ under HASP, but by only $9\%$ under communication-oriented resource allocation. This further confirms that the benefit of local computation depends on the label composition of the sensed data.

The rest of this paper is organized as follows. Section \ref{sec_system_model} presents the scenario and system model. Section \ref{sec_convergence} characterizes the local data distribution and derives the convergence bound. Section \ref{sec_problem_formulation_solution} formulates the resource allocation problem and develops the proposed algorithm. Section \ref{sec_results} provides the numerical results, and Section \ref{sec_conclusion} concludes the work. 
\par\vspace{-5pt}

\begin{figure}[!t]
\setlength{\abovecaptionskip}{-0.1cm}
\centering
\includegraphics[scale=0.25]{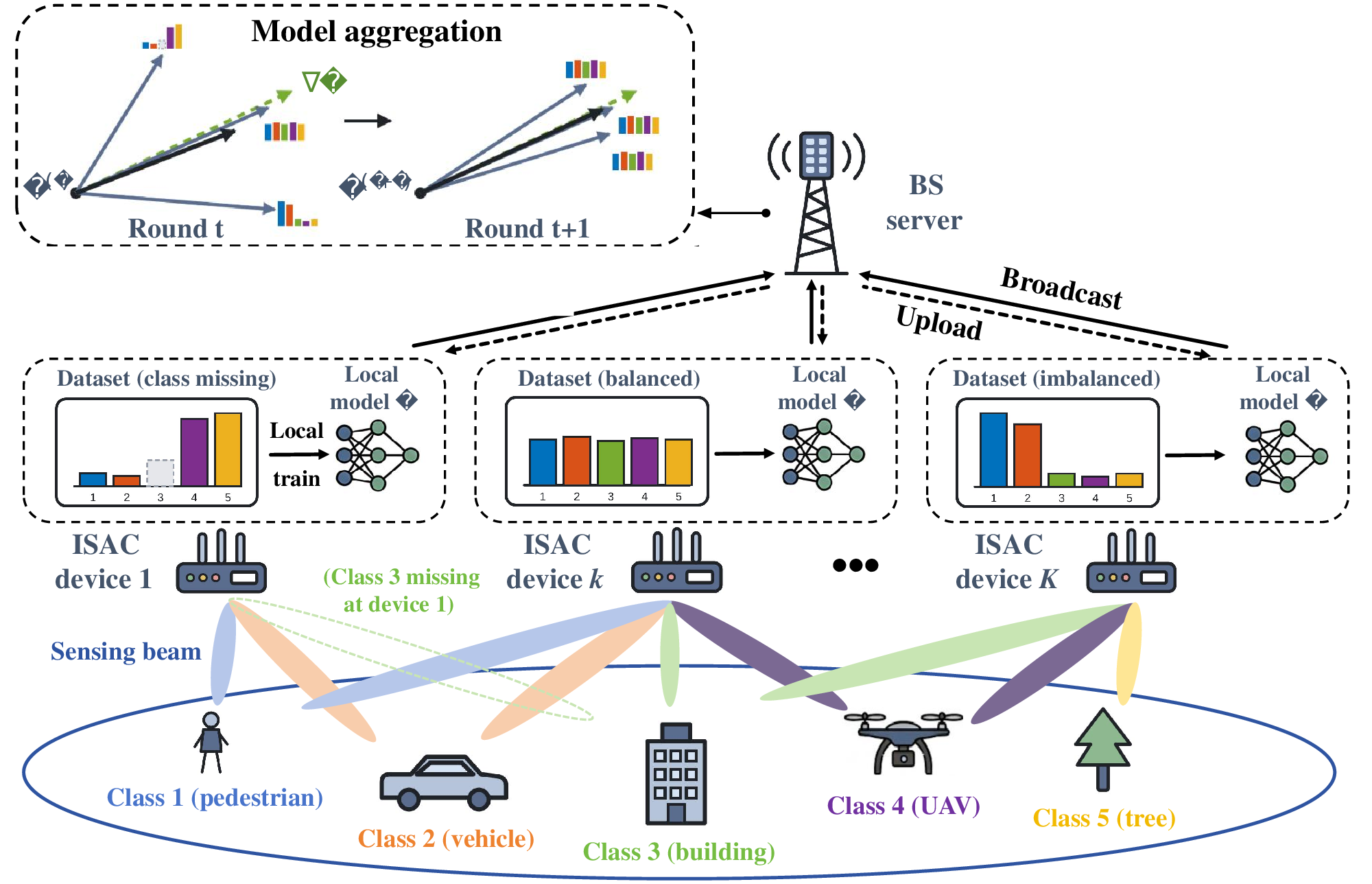}
\caption{The considered ISAC-enabled FL system, where each device senses the targets of $J$ classes with dual-functional beams to acquire its local training data and uploads its local model to the BS. The dashed beam denotes a target whose sensing constraint cannot be met by the device.}
\label{fig_scenario}
\vspace{-12pt}
\end{figure}

\section{System Model}
\vspace{-2pt}
\label{sec_system_model}

As depicted in Fig. \ref{fig_scenario}, we consider a federated edge learning system assisted by integrated 
sensing and communication (ISAC).
The system consists of a base station (BS) acting as the central 
parameter server and $K$ ISAC-enabled devices, indexed by the set 
$\mathcal{K} = \{1, \ldots, K\}$, each of which transmits dual-functional signals to simultaneously upload its local model and sense targets in its surrounding environment. 
Specifically, each device collects data about its surrounding environment through its on-board sensors, such as radar, cameras and lidar. This paper considers radar sensing as a concrete instance, in which the sensing function extracts the range, angle and Doppler information of the targets from the received echoes \cite{falcone2012localization}. The processed echo of each target carries its radar signature, such as the range–Doppler profile, and constitutes a training sample for recognition tasks such as human motion recognition and vehicle or UAV classification \cite{liu2022toward, chen2024uav}.
The BS is equipped with $M_t$ receive antennas, while each device is equipped with $N_t$ transceiver antennas. The devices collaboratively train a DNN model under the coordination of the BS using the data collected by sensing.
\par\vspace{-3pt}

\subsection{Transmit Signal Model}
\vspace{-2pt}
\label{sec_signal}
To fully utilize the radio resources, the devices periodically transmit the dual-functional signals for simultaneous uplink communication and target sensing in each round.
Specifically, the transmit signal of device $k$ in time slot $n$ of global round $t$ is modeled as the superposition of linearly precoded radar waveforms $s_k^{(t)}[n]$ and symbols $c_k^{(t)}[n]$, given by \cite{liu2021cramer}
\begin{equation}
\label{eq_signal}
    \mathbf{x}_k^{(t)}[n]=\mathbf{w}_{c,k}^{(t)} c_k^{(t)}[n] + \mathbf{W}_{s,k}^{(t)} s_k^{(t)}[n],
\end{equation}
where $\mathbf{w}_{c,k}^{(t)} \in \mathbb{C}^{N_t \times 1}$ and $\mathbf{W}_{s,k}^{(t)} \in \mathbb{C}^{N_t \times N_t}$ denote the communication beamforming vector and sensing beamforming matrices to be optimized for the current round, respectively. We assume $\mathbb{E}[| c_k^{(t)} |^2]=1$, $\mathbb{E}[s_k^{(t)}[n](s_k^{(t)}[n])^H]=\mathbf{I}_{N_t}$ and $\mathbb{E}[c_k^{(t)}[n](s_k^{(t)}[n])^H]=\mathbf{0}$.
The average transmit power of device $k$ in each time slot is constrained by
\begin{small}
\begin{equation}
\label{eq_power_constraint}
    \| \mathbf{w}_{c,k}^{(t)} \|^2 + \| \mathbf{W}_{s,k}^{(t)} \|_F^2 \leq P_k^{\text{max}}, \ \forall k, t,
\end{equation}
\end{small}where $P_k^\text{max}$ is the maximum transmit power of device $k$.
\par\vspace{-3pt}

\subsection{Radar Sensing Model}
\label{sec_radar}
After transmitting the ISAC signals in each round, the devices can extract information about the target by processing the received echo signal, thereby obtaining the latest training samples.
We consider $J$ distinct data classes, indexed by $\mathcal{J}=\{1, \ldots,J \}$, where each class corresponds to a different category of sensing target (e.g., human, UAV and buildings). Specifically, for each class $j \in \mathcal{J}$, there exists a corresponding target of interest in the environment, referred to as the class-$j$ target.
We assume that the class and the direction of each target are known before the sensing decisions are made, e.g., from a detection stage or an environment map maintained by the BS, both of which vary on a much longer time scale than the training rounds \cite{liu2020radar, zeng2021toward}. The training phase thus corresponds to a supervised data-collection stage, in which radar signatures extracted from echoes of the class-$j$ target are labeled as class $j$, as is 
standard in radar-based recognition datasets and sensing-assisted FL \cite{liu2022toward, jiang2026}. 
We introduce a binary sensing scheduling variable $a_{k,j}^{(t)} \in \{0,1\}$, where $a_{k,j}^{(t)} =1$ indicates that the class-$j$ target is sensed by device $k$ at the $t$-th round, and $a_{k,j}^{(t)} =0$ otherwise.
Let $\rho_k$ denote the number of training samples that device $k$ collects per second from each scheduled target. The total number of class-$j$ samples collected by device $k$ over the sensing duration $T_{s,k}$ is $\Delta D_{k,j}^{(t)}=a_{k,j}^{(t)} \rho_k T_{s,k}$ \cite{hu2025differentially, liu2022toward}. 
Accordingly, the number of newly collected samples at device $k$ is obtained by summing over all classes, $\Delta D_k^{(t)}=\sum_{j\in \mathcal{J}} \Delta D_{k,j}^{(t)}$.
By round $t+1$, the cumulative local dataset size at device $k$ is
\begin{small}
\begin{equation}
\label{eq_cumulative_local_dataset}
    D_k^{(t+1)}=D_k^{(t)}+\Delta D_k^{(t)}=D_k^{(t)} + \sum_{j=1}^J a_{k,j}^{(t)} \rho_k T_{s,k}.
\end{equation}
\end{small}Let $\theta_{k,j}$ denote the azimuth angle of class-$j$ target relative to device $k$, 
we consider a monostatic system in which the same antenna array is used for signal transmission and echo reception. Since each device simultaneously transmits and receives during the phase, the self-interference is assumed to be sufficiently suppressed through analog and digital cancellation \cite{xiao2022waveform} and is therefore omitted from the following echo model. 
The $n$-th snapshot of the echo received by device $k$ is denoted by the following equivalent spatial-domain model \cite{liu2022integrated}
\begin{small}
\begin{equation}
\label{eq_sensing_receive_signal}
    \mathbf{y}_{s,k}^{(t)}[n]=\sum_{j=1}^J \beta_{k,j} \mathbf{\alpha}(\theta_{k,j})\mathbf{\alpha}^H(\theta_{k,j})\mathbf{x}_k^{(t)}[n] + \mathbf{z}_s[n],
\end{equation}
\end{small}where $\mathbf{\alpha}(\theta_{k,j})=[1,...,e^{j\pi(N_t-1)\sin(\theta_{k,j})}]^T \in \mathbb{C}^{N_t \times 1}$ is the steering vector of the antenna array, which is assumed to be a uniform linear array (ULA) with half-wavelength antenna spacing. $\beta_{k,j}$ denotes the complex reflection coefficient depending on the radar cross section (RCS) and path loss between device $k$ and the class-$j$ target, and $\mathbf{z}_s[n]$ is the additive white Gaussian noise (AWGN) with zero mean and $\sigma^2_s$ variance, i.e., $\mathbf{z}_s[n] \sim \mathcal{CN}(0, \sigma^2_s \mathbf{\textit{I}}_{N_t})$.

If device $k$ senses the class-$j$ target, it applies the unit-norm spatial matched filter $\mathbf{v}_{k,j}=\mathbf{\alpha}(\theta_{k,j})/\sqrt{N_t}$ to the received snapshots and correlates the output with the known waveform $\mathbf{x}_k^{(t)}[n]$. We assume that the targets are resolvable in the joint angle-delay-Doppler domain, so that the residual inter-target interference after target separation is negligible.
The resulting sensing SNR of the class-$j$ target is $\gamma_{k,j}^{(t)}=| \beta_{k,j} |^2 N_t \alpha^H(\theta_{k,j}) \mathbf{R}_k^{(t)} \alpha(\theta_{k,j})\sigma^{-2}_s$, where $\mathbf{R}_k^{(t)}$ is the covariance of the transmit signal, given by
\begin{small}
\begin{equation}
    \mathbf{R}_k=\mathbb{E}[\mathbf{x}_k[n]\mathbf{x}_k^H[n]]=\mathbf{w}_{c,k}\mathbf{w}_{c,k}^H + \mathbf{W}_{s,k}\mathbf{W}_{s,k}^H.
\end{equation}
\end{small}Since detection probability and parameter estimation accuracy both improve monotonically with sensing SNR \cite{richards2005fundamentals}, a threshold $\gamma_{\text{th}}$ is adopted to guarantee the quality of sensed data if device $k$ senses the class-$j$ target \cite{hu2025differentially, du2025flisc}. The requirement is written as
\begin{small}
\begin{equation}
\label{eq_sensing_snr_constraint}
    \gamma_{k,j}^{(t)} \geq a_{k,j}^{(t)}\gamma_{\text{th}}, \quad \forall k,j.
\end{equation}
\end{small}
\begin{remark}
\label{remark1}
    The radar-based model in this section serves as a concrete instance of the framework. The analysis in Section \ref{sec_convergence} depends on the sensing process only through the scheduling variables and the number of acquired samples. The framework therefore extends to other sensing modalities, e.g., camera- or lidar-based sensing under a limited sensing budget by replacing the physical-layer constraints in Section \ref{sec_problem_formulation_solution}.
\end{remark}
\par\vspace{-9pt}

\IEEEpubidadjcol
\subsection{Communication Model}
\vspace{-3pt}
For notational simplicity, the global round index $t$ is omitted in this subsection unless otherwise specified.
Since all devices sense and communicate simultaneously over the whole ISAC phase, we adopt FDMA for uplink model uploading. The dual-functional ISAC signal of each device occupies an orthogonal frequency band, so that inter-device communication interference is avoided. The orthogonality is required only to separate the model uploads at the BS, whereas the sensing of each device relies on the echo of its own signal.
The received signal at the BS from device $k$ is given by
\begin{equation}
\begin{aligned}
    \mathbf{y}_{c,k}[n] &=\mathbf{H}_k \mathbf{x}_k[n] + \mathbf{z}_c[n] \\
    &= \mathbf{H}_k\mathbf{w}_{c,k} c_{k}[n] + \mathbf{H}_k \mathbf{W}_{s,k} s_k[n] + \mathbf{z}_c[n],
\end{aligned}
\end{equation}where $\mathbf{H}_k \in \mathbb{C}^{M_t \times N_t}$ denotes the uplink MIMO channel matrix from device $k$ to the server, $\mathbf{z}_c[n] \sim \mathcal{CN}(0, \sigma^2_c \mathbf{\textit{I}}_{M_t})$ is the AWGN. Since the sensing waveform is known to the BS and $\mathbf{H}_k$ is available through channel estimation, the sensing interference to communication can be canceled. The transmission rate of device $k$ is given by
\begin{small}
\begin{equation}
\label{eq_uploading_rate}
    r_k=B_k \log_2 \Big(1 + \frac{| \mathbf{u}_k^H \mathbf{H}_k \mathbf{w}_{c,k} |^2}{ \sigma^2_c \| \mathbf{u}_k \|^2 } \Big),
\end{equation}
\end{small}where $\mathbf{u}_k \in \mathbb{C}^{M_t \times 1}$ is the receiver combiner. 
$B_k$ is the bandwidth allocated to device $k$, which satisfies $\sum_k B_k \leq B_{\text{total}}$. Therefore, the noise power can be further expressed as $\sigma^2_c= B_kN_0$, where $N_0$ is the power spectral density (PSD). Since the local model of size $Z(w)$ bits must be uploaded within the duration of ISAC $T_{s,k}$, the constraint on model upload is given by $r_kT_{s,k} \geq Z(w)$. The downlink global model broadcast is assumed to be reliable given the high available transmit power of the BS, and its latency and energy consumption are neglected compared to those of uplink model uploading and local computation.
\par\vspace{-5pt}

\IEEEpubidadjcol
\subsection{Federated Learning Model}
\vspace{-3pt}
In the considered FL framework, the dataset held by each device keeps evolving across rounds. This affects the convergence of FL in a dynamic manner, and therefore must be explicitly captured in both the system model and the subsequent convergence analysis. 
Prior to the start of FL, we assume that each device $k$ initially holds a small dataset $\mathcal{D}_k^{(0)}$ of size $D_k^{(0)} > 0$, and the server initializes a global model $w^{(0)}$ then broadcasts it to all participating devices for local training in the first round. The devices then carry out the FL procedure in an iterative manner, as detailed in the following.
\subsubsection{Local training} 
We denote a data sample by $(x,y)$, where $x$ is the input obtained from the sensing process and $y \in \mathcal{J}$ is its class label corresponding to the sensed target category. Let $f\big(x,y;w\big)$ denote the sample-wise loss function (e.g., the cross-entropy loss). The local loss function of device $k$ is then defined as \cite{li2019convergence}
\begin{small}
\begin{equation}
\label{eq_local_loss}
    F_k^{(t)}\big(w\big) = \frac{1}{D_k^{(t)}} \sum_{(x,y)\in D_k^{t}} f\big(x,y;w\big).
\end{equation}
\end{small}During each training round, device $k$ initializes the local model as $w_{k,0}^{(t)}=w^{(t)}$, then updates the model by running $E_L$ steps of stochastic gradient descent
(SGD), i.e.,
\begin{small}
\begin{equation}
\label{eq_sgd_update}
    w_{k,i+1}^{(t)}=w_{k,i}^{(t)} - \eta_{t} \nabla F_k^{(t)}\big(w_{k,i}^{(t)}; \xi_{k,i}^{(t)}\big),
\end{equation}
\end{small}where $i=0,...,E_L-1$, $\eta_{t}$ is the learning rate, and $\nabla F_k^{(t)}\big(w_{k,i}^{(t)}; \xi^{(t)}\big)$ is the gradient on sampled mini-batch data $\xi_{k,i}^{(t)}$. Once local training has been completed, the local model is updated as $w_k^{(t+1)} = w_{k,E_L}^{(t)}$. Let $f_k$ (in cycles/s) denote the CPU frequency at device $k$ and $\phi_k$ denote the number of CPU cycles required to process one data sample at device $k$. 
Let $b_k$ denote the mini-batch size. The local computation latency for $E_L$ local SGD steps of device $k$ is given by $T_{c,k}=E_L \phi_k b_kf_k^{-1}$ \cite{chen2020joint, yang2020energy}.
The total latency of device $k$ in one round is constrained by
\begin{small}
\begin{equation}
\label{eq_latency_constaint}
    T_{s,k} + T_{c,k} = \tau^{\text{max}}, \quad \forall k \in \mathcal{K},
\end{equation}
\end{small}
\subsubsection{Model upload and sensing} Each device then uploads the local model $w_k^{(t+1)}$ to the central server via the uplink wireless channel, and simultaneously performs sensing using the ISAC signal. During this phase, the data samples obtained from sensing are admitted into the local dataset $\mathcal{D}_k^{(t+1)}$ and become available for local training in the next round.
\subsubsection{Global aggregation} After receiving the local models from all devices, the server performs FedAvg \cite{mcmahan2017communication} to aggregate the models. The resulting global model is given by
\begin{equation}
\label{eq_fedavg_aggregation}
    w^{(t+1)} = \sum_{k=1}^K \frac{D_k^{(t)}}{D^{(t)}}w_k^{(t+1)},
\end{equation}
where $D^{(t)}=\sum_{k\in \mathcal{K}}D_k^{{(t)}}$ is the total number of samples across all devices accumulated up to round $t$. The updated global model $w^{(t+1)}$ is then sent back to the devices for the next round. The above steps are repeated until the global loss function is minimized, and the goal of the FL procedure is to find the optimal global model $w^*$ that minimizes the global loss function, i.e., $w^*=\arg \min_{w} F\big(w\big)$,
where $F\big(w\big)$ is the class-balanced population loss, which will be formally defined in the next section.
\par\vspace{-3pt}

\section{Convergence Analysis}
\par\vspace{-3pt}
\label{sec_convergence}
Existing convergence analyses of wireless FL characterize how the physical layer affects the learning performance through the reliability of the model upload, the amount of sensed data and the privacy requirement \cite{chen2020joint, du2025flisc, hu2025differentially, jiang2026}, whereas the label composition of the data has not been accounted for. 
In this section, we analyze the convergence of the proposed framework with the label-distribution deviation retained as an explicit term, which establishes the relationship between sensing schedule $\{a_{k,j}^{(t)} \}$ and learning performance.
\par\vspace{-3pt}

\subsection{Local Label Distribution and Deviation Metric}
\par\vspace{-3pt}
We begin by formalizing the class distribution held by each device, which serves as the bridge between the sensing scheduling and the convergence analysis. 
Recall that $D_{k,j}^{(t)}$ denotes the number of class-$j$ samples accumulated at device $k$ by round $t$, the label distribution is defined as the vector $\mathbf{p}_k^{(t)}=[p_{k,1}^{(t)},...,p_{k,J}^{(t)} ]^T$, where
\begin{small}
\begin{equation}
\label{eq_label_distribution}
    p_{k,j}^{(t)}=\frac{D_{k,j}^{(t)}}{D_k^{(t)}}=\frac{D_{k,j}^{(t-1)}+a_{k,j}^{(t-1)} \rho_k T_{s,k}^{(t-1)}}{\sum_{j=1}^J \Big(D_{k,j}^{(t-1)}+a_{k,j}^{(t-1)} \rho_k T_{s,k}^{(t-1)} \Big)}, \quad \forall j \in \mathcal{J},
\end{equation}
\end{small}denotes the proportion of class-$j$ samples at device $k$. 
We define a desired reference label distribution for measuring the label-distribution deviation. To promote class balance across the system, we adopt the uniform distribution as the reference\footnote{The uniform reference corresponds to the class-balanced population loss \eqref{eq_fixed_global_loss}, in which all classes are of equal importance. Other target distributions can be adopted by replacing $\bar{\mathbf{p}}$ without changing the analysis below.}, i.e., $\bar{\mathbf{p}} = \frac{1}{J}\mathbf{1}$, with $\bar{p}_j=1/J$ denoting the $j$-th entry.
Under this reference, a device whose local distribution $\mathbf{p}_k^{(t)}$ is close to uniform is nearly class-balanced with respect to the reference label distribution, whereas a large deviation from $\bar{\mathbf{p}}$ indicates a highly label-skewed and non-IID local dataset. Inspired by the EMD-based non-IID analysis in \cite{zhao2018federated}, we quantify the label-distribution deviation of each device using the $L_1$-type deviation between the local label distribution of device $k$ and the reference distribution. Specifically, the deviation level of device $k$ at round $t$ is defined as
\begin{small}
\begin{equation}
\label{eq_emd}
    \delta_k^{(t)} \triangleq  \sum_{j=1}^J | p_{k,j}^{(t)} -  \bar{p}_j | = \sum_{j=1}^J \Big | \frac{D_{k,j}^{(t)}}{D_k^{(t)}} - \frac{1}{J} \Big |.
\end{equation}
\end{small}
The deviation $\delta_k^{(t)}$ quantifies how far the local label distribution of device $k$ is from the class-balanced reference and thereby how far the local gradient is biased away from the global gradient. 
In the considered framework, the local dataset and the underlying distribution evolve across rounds, which results in a time-varying empirical training objective. To evaluate all model iterates under a common learning objective, we apply the class-conditional loss defined in \cite{zhao2018federated}, given by
\begin{small}
\begin{equation}
\label{eq_class_conditional_loss}
    \mathcal{L}_j\big(w\big) = \mathbb{E}_{x | y=j}\Big[f\big(x,j;w\big)\Big], \quad \forall j \in \mathcal{J}.
\end{equation}
\end{small}
Accordingly, the global loss function for a balanced label distribution is defined as
\begin{small}
\begin{equation}
\begin{aligned}
\label{eq_fixed_global_loss}
F\big(w\big) &\triangleq \sum_{j=1}^{J} \bar{p}_j \mathcal{L}_j\big(w\big)= \frac{1}{J} \sum_{j=1}^{J} \mathcal{L}_j\big(w\big).
\end{aligned}
\end{equation}
\end{small}

\subsection{Assumptions and Preliminary Derivations}
\label{sec_prepare}
To facilitate the analysis of the expected convergence rate, we make the following assumptions \cite{chen2020joint, hu2025differentially, du2025flisc, wan2021convergence}.

\subsubsection{Assumption 1 ($L$-smoothness)} The sample-wise loss function $f\big(x,y;\cdot \big)$ is $L$-smooth for any sample (x,y), i.e., $\big\| \nabla f\big(x,y;w\big) - \nabla f\big(x,y;w'\big) \big\| \leq L \big\| w - w' \big\|$ for all $w$, $w'$.
Consequently, the class-conditional loss $\mathcal{L}_j\big(w\big)$, the local loss $F_k^{(t)}\big(w\big)$ for all $t$, and global objective $F\big(w\big)$ are all $L$-smooth.

\subsubsection{Assumption 2 ($\mu$-PL condition)} The global loss function $F\big(w\big)$ satisfies the Polyak-Łojasiewicz (PL) inequality with parameter $\mu > 0$, i.e., $\big\| \nabla F\big(w\big) \big\|^2 \geq 2\mu\big(F\big(w\big)-F^*\big)$, where $F^*$ denotes the minimum of the loss function.

\subsubsection{Assumption 3 (Unbiased Gradient with Bounded Variance)} For each device $k$, the stochastic gradient computed over a randomly sampled mini-batch $\xi$ of size $b_k$ is an unbiased estimator of the full local gradient, i.e., $\mathbb{E}_{\xi}\big[\nabla F_k^{(t)}\big(w; \xi\big)\big] = \nabla F_k^{(t)}\big(w\big)$, 
and its variance is bounded by \cite{li2019convergence}
\begin{small}
\begin{equation}
    \mathbb{E}_{\xi}\big[\| \nabla F_k^{(t)}\big(w; \xi\big)- \nabla F_k^{(t)}\big(w\big) \|^2\big] \leq \frac{\sigma^2}{b_k},
\end{equation}
\end{small}where $\sigma^2$ is a constant and the expectation $\mathbb{E}_{\xi}$ is taken over the random mini-batch sampling. 

\subsubsection{Assumption 4 (Shared Class-Conditional Distribution)} For each class $j$, the class-$j$ samples held by any device are drawn from a common
class-conditional distribution, so that the population loss $\mathcal{L}_j(w)$ defined in \eqref{eq_class_conditional_loss} is assumed to be common to all devices and invariant across global rounds. 
Accordingly, let $\mathcal{D}_{k,j}^{(t)}$ denote the subset of class-$j$ samples, with $| \mathcal{D}_{k,j}^{(t)} |=D_{k,j}^{(t)}$. Grouping the samples in \eqref{eq_local_loss} gives
\begin{small}
\begin{equation}
\label{eq_assump_4}
    F_k^{(t)}(w) = \sum_{j=1}^{J} p_{k,j}^{(t)}
   \underbrace{\frac{1}{D_{k,j}^{(t)}} \sum_{(\mathbf{x},y)\in\mathcal{D}_{k,j}^{(t)}} f(\mathbf{x},j;\mathbf{w})}_{\text{empirical estimate of } L_j(w)},
 \quad \forall k\in\mathcal{K},
\end{equation}
\end{small}where the class-wise averages, evaluated only for nonempty classes, estimate the population losses $\mathcal{L}_j(w)$.
The gradient of the empirical local loss is assumed to deviate from that of its population counterpart $\sum_j p_{k,j}^{(t)} \mathcal{L}_j(w)$ by \cite{wan2021convergence, jiang2026}
\begin{small}
\begin{equation}
\label{eq_gradient_class_wise}
\big\|\nabla F_k^{(t)}(w) - \sum_{j=1}^{J} p_{k,j}^{(t)} \nabla \mathcal{L}_j(w)\big\|^2
 \le \frac{\sigma^2}{D_k^{(t)}}, \quad \forall w,\ \forall k\in\mathcal{K},
\end{equation}
\end{small}
where $\sigma^2$ is the per-sample gradient variance in Assumption 3. Assumptions 3 and 4 thus bound the two levels of sampling in the system, both of which are averages of independent per-sample gradients and are therefore governed by the same variance $\sigma^2$: (1) a mini-batch of $b_k$ samples drawn from the local dataset deviates from the local gradient by $\sigma^2/b_k$, and (2) the local dataset of $D_k^{(t)}$ samples drawn from the class-conditional distributions deviates from its population mixture by $\sigma^2/D_k^{(t)}$. The deviation in \eqref{eq_gradient_class_wise} vanishes as the local dataset grows, whereas the label distribution $p_{k,j}^{(t)}$ are governed by the
sensing schedule through \eqref{eq_label_distribution}.

\subsubsection{Assumption 5 (Bounded Class-Conditional Gradient)} At each round $t$, the class-conditional gradient satisfies \cite{zhao2018federated}
\begin{small}
\begin{equation}
\label{eq_assump_5}
    \big\| \nabla \mathcal{L}_j\big(w^{(t)}\big) \big\| \leq g_{\text{max}}, \forall j,
\end{equation}
\end{small}where $g_\text{max} > 0$ is a constant. 
\vspace{-6pt}

\begin{lemma}
\label{lemma_gradient_deviation}
    Under the above assumptions, for any device $k$ and global round $t$, the deviation between the local gradient and the gradient of the fixed global objective is bounded by
    \begin{small}
    \begin{equation}
    \label{eq_lemma_gradient_deviation}
        \big\| \nabla F_k^{(t)}\big(w^{(t)}\big) - \nabla F\big(w^{(t)}\big) \big\|^2 \leq 2 g_\text{max}^2 \big(\delta_k^{(t)}\big)^2 + \frac{2\sigma^2}{D_k^{(t)}}.
    \end{equation}
    \end{small}
\end{lemma}
\begin{proof}
    By the definition of the global objective in \eqref{eq_fixed_global_loss}, the gap between the local gradient and the global gradient can be expressed as
    \vspace{-6pt}
    \begin{small}
    \begin{equation}
        \begin{aligned}
            \nabla F_k^{(t)}\big(w^{(t)}\big) -  \nabla F\big(w^{(t)}\big) &= \Big[\nabla F_k^{(t)}\big(w^{(t)}\big) - \sum_{j=1}^J p_{k,j}^{(t)} \nabla \mathcal{L}_j \big(w^{(t)} \big) \Big] \\
            &+ \sum_{j=1}^J \Big(p_{k,j}^{(t)} - \bar{p}_j \Big) \nabla \mathcal{L}_j\big(w^{(t)}\big).
        \end{aligned}
    \end{equation}
    \end{small}The norm of the first term is bounded by $\sigma/\sqrt{D_k^{(t)}}$ by \eqref{eq_gradient_class_wise}. For the second term, the triangle inequality and \eqref{eq_assump_5} give
    \vspace{-6pt}
    \begin{small}
        \begin{equation}
            \begin{aligned}
                \Big \| \sum_{j=1}^J \Big(p_{k,j}^{(t)} - \bar{p}_j \Big) \nabla \mathcal{L}_j\big(w^{(t)}\big) \Big \| 
                &\leq g_\text{max} \sum_{j=1}^J | p_{k,j}^{(t)} - \bar{p}_j | = g_\text{max} \delta_k^{(t)},
            \end{aligned}
        \end{equation}
    \end{small}where the equality follows from the definition of the deviation level in \eqref{eq_emd}. Finally, applying the Cauchy–Schwarz inequality and substituting the two bounds above yields \eqref{eq_lemma_gradient_deviation}.
    \vspace{-9pt}
\end{proof}
Lemma \ref{lemma_gradient_deviation} establishes a direct connection between the sensing scheduling variables $a_{k,j}^{(t)}$ and local gradients $\nabla F_k^{(t)}(w)$. Specifically, the sensing decisions determine the local label distribution $\mathbf{p}_{k}^{(t)}$, which further determine the label-distribution deviation $\delta_k^{(t)}$. Therefore, reducing $\delta_k^{(t)}$ or enlarging $D_k^{(t)}$ decreases the upper bound on the deviation between the local gradient and the gradient of the global objective.
\par\vspace{-9pt}

\subsection{Convergence Performance}
\vspace{-3pt}
\begin{theorem}
\label{theorem_convergence}
    Under the above assumptions, if the learning rate satisfies $\eta_t E_L \leq \frac{1}{10L}$, after $T$ global rounds, the expected optimality gap is upper-bounded by
    \begin{small}
    \begin{equation}
    \label{eq_theorem_1}
        \begin{aligned}
            \mathbb{E} \Big[F\big(w^{(T)} \big) &- F^* \Big] \leq \Bigg(\prod_{t=0}^{T-1 }\mathcal{X}_t \Bigg) \Big[F\big(w^{(0)}\big) - F^*\Big] \\
            &+ \sum_{t=0}^{T-1} \Bigg(\prod_{s=t+1}^{T-1}\mathcal{X}_s \Bigg) \Bigg[ \frac{3L\eta_t^2 E_L^2}{4} V_t \\
            & + \underbrace{\frac{5\eta_t E_L}{2} \Big[g_\text{max}^2  H_t + \frac{K\sigma^2}{D^{(t)}}\Big]}_{\text{sensing-induced error}} \Bigg],
        \end{aligned}
    \end{equation}
    \end{small}where $\mathcal{X}_t \triangleq 1 - \frac{\mu \eta_t E_L}{2}$ and
    \begin{small}
        \begin{equation}
        \label{eq_definition_H_V}
            H_t \triangleq \sum_{k=1}^K \frac{D_k^{(t)}}{D^{(t)}}\big(\delta_k^{(t)} \big)^2, \quad V_t \triangleq \sum_{k=1}^K \frac{D_k^{(t)}}{D^{(t)}} \frac{\sigma^2}{b_k}
        \end{equation}
    \end{small}are the weighted label deviation which measures the aggregate deviation of the local label distributions from class balance, and the weighted mini-batch variance, respectively.
\end{theorem}
\begin{proof}
    Please refer to Appendix A.
    \vspace{-9pt}
\end{proof}
The above theorem shows that the convergence upper bound consists of three components. The first term is the initial optimality gap $F\big(w^{(0)}\big) - F^*$, which decays geometrically over the rounds since $\mathcal{X}_t < 1$.
The second term captures the stochastic gradient noise caused by mini-batch sampling. The third term characterizes the degradation caused by the sensed data.
In particular, reducing the weighted label-distribution deviation and enlarging the local datasets both tighten the convergence upper bound. Since the sensing decisions in round $t$ determine the local label distributions used for training in round $t+1$, they affect the corresponding label-deviation term in the next-round convergence bound.
\vspace{-6pt}
\begin{Cor}
\label{cor_1}
    Consider a static sensing schedule $a_{k,j}^{(t)}=a_{k,j}$, and a constant learning rate $\eta_t=\eta$ with $\eta E_L \leq 1/10L$. Then, as $t \rightarrow \infty$, the local label distribution in \eqref{eq_label_distribution} converges to $p_{k,j}^{\infty} = a_{k,j}/\sum_{j \in \mathcal{J}} a_{k,j}$, irrespective of the initial datasets $\{D_k^{(0)} \}$, and consequently $H_t$ and $V_t$ in \eqref{eq_definition_H_V} converge to $H_\infty$ and $V_\infty$ respectively, which are obtained by replacing $\delta_k^{(t)}$ with $\delta_k^{\infty} = \sum_j | a_{k,j}/\sum_j a_{k,j} - 1/J |$ and $D_k^{(t)} / D^{(t)}$ with $\rho_k T_{s,k} \sum_{j} a_{k,j} / \sum_k (\rho_k T_{s,k} \sum_{j} a_{k,j})$. Then, the expected optimality gap satisfies
    \begin{small}
    \begin{equation}
        \begin{aligned}
            \limsup_{T \rightarrow \infty}  \mathbb{E}\Big[F \big(w^{(T)} \big) - F^* \Big] \leq \frac{5 g_\text{max}^2}{\mu}H_\infty + \frac{3L \eta E_L}{2\mu}V_\infty
        \end{aligned}
    \end{equation}
    \end{small}
\end{Cor}
\begin{proof}
    Since $D_{k,j}^{(t)}=D_{k,j}^{(0)} + t a_{k,j} \rho_k T_{s,k}$ grows linearly in $t$, the stated limits of $p_{k,j}^{(t)}$ and the aggregation weights follow directly. Moreover, $D^{(t)}$ grows linearly in $t$, so the finite-sample term $K\sigma^2/D^{(t)}$ and its weighted sum vanish.
    Setting $\eta_t = \eta$ in \eqref{eq_theorem_1} gives $1-\frac{\mu \eta E_L}{2} \in (0,1)$, under which the initial-gap term vanishes and the weighted sums of $H_t$ and $V_t$ converge to $2H_\infty/ \mu \eta E_L$ and $2V_\infty/ \mu \eta E_L$, respectively. Substituting these limits yields the result.
    \vspace{-6pt}
\end{proof}
\begin{remark}
\label{remark2}
    Corollary \ref{cor_1} reveals the following insights. 
    First, the initial data imbalance asymptotically diminishes as sensing proceeds, since the sensed samples accumulate linearly in $t$ and eventually dominate the initial dataset. The residual error floor is governed solely by the scheduling variables $\{a_{k,j}\}$.
    Second, the sampling-noise floor vanishes as $\eta$ approaches $0$, whereas the scheduling-induced floor $5 g_\text{max}^2 H_\infty/\mu $ is independent of both the learning rate and the number of rounds. 
    Moreover, $H_\infty$ vanishes if and only if each device senses all $J$ classes uniformly, i.e., for a static schedule in which every device senses $n$ classes, $\delta^{\infty}=2(1-n/J)$ and hence $H_\infty=[2(1-n/J)]^2$, which vanishes only when $n=J$. These limits will be verified later in Section \ref{sec_simulation_results}.
\end{remark}

The sensing schedule in round $t$ determines the size and label distribution of the data used for training in round $t+1$ through \eqref{eq_cumulative_local_dataset} and \eqref{eq_label_distribution}. Since the mini-batch size is typically chosen as a common training hyperparameter across devices, we set $b_k=b$ for all $k$. 
By omitting the coefficient independent of the sensing variables, we obtain the per-round objective as
\begin{small}
\begin{equation}
\label{eq_optimization_objective}
    \Theta^{(t)} \triangleq \sum_{k=1}^{K} \frac{D_k^{(t+1)}}{D^{(t+1)}}\Big(\delta_k^{(t+1)} \Big)^2 + \frac{K \sigma^2}{g_\text{max}^2 D^{(t+1)}}.
\end{equation}
\end{small}

\section{Problem Formulation And Proposed Solution}
\label{sec_problem_formulation_solution}
\subsection{Problem Formulation}
Based on the convergence analysis, we now formulate the per-round ISAC resource allocation problem. At the beginning of each global round $t$, the BS determines the sensing schedule $\mathbf{a}^{(t)}\triangleq \{\mathbf{a}_k^{(t)} \}_{k \in \mathcal{K}}$ with $ \mathbf{a}_k^{(t)} \triangleq [a_{k,1}^{(t)},...,a_{k,J}^{(t)}]^T$, the transmit beamformers and the bandwidth allocation $\mathbf{B}^{(t)} \triangleq \{B_k^{(t)} \}_{k \in \mathcal{K}}$,
and broadcasts them to the devices together with the global model. We assume that the uplink CSI is available at the BS, and that each device $k$ reports its current dataset size $D_{k,j}^{(t)}$ along with the local model parameters.
The optimization problem of round $t$ is then formulated as
\begin{small}
\begin{subequations}\label{eq_P_1}
\begin{align}
(\mathrm{P1}):\quad
\min_{\substack{\mathbf{a}^{(t)},\mathbf{B}^{(t)},\\
                \{\mathbf{w}_{c,k}^{(t)},\mathbf{W}_{s,k}^{(t)}\}}}\  &\Theta^{(t)}\big(\mathbf{a}^{(t)}\big) \label{eq_P_obj}\\
\text{s.t.}\quad
& \| \mathbf{w}_{c,k}^{(t)} \|^2 + \| \mathbf{W}_{s,k}^{(t)} \|_F^2 \leq P_k^{\text{max}}, \ \forall k, \\
& \gamma_{k,j}^{(t)} \geq a_{k,j}^{(t)}\gamma_{\text{th}}, \quad \forall k,j, \\
& r_k^{(t)}T_{s,k} \geq Z(w), \quad \forall k, \label{eq_P_b}\\
&\sum_{k=1}^K a_{k,j}^{(t)} \geq 1, \quad \forall j, \label{eq_P_c}\\
& \sum_{j=1}^J a_{k,j}^{(t)} \leq N_t, \quad \forall k, \label{eq_P_d}\\
& \sum_{k=1}^{K} B_k^{(t)} \le B_{\mathrm{total}}, \ B_k^{(t)} \ge 0, \quad \forall k, \label{eq_P_e}\\
& a_{k,j}^{(t)} \in \{0,1\},\ 
  \quad \forall k,\ j. \label{eq_P_f}
\end{align}
\end{subequations}
\end{small}Constraint \eqref{eq_P_b} requires the $k$-th local model to be uploaded within the given duration $T_{s,k}$. Constraint \eqref{eq_P_c} ensures that each class is sensed by at least one device in each round, and constraint \eqref{eq_P_d} limits the number of targets a device can sense simultaneously, since the antenna array resolves at most $N_t$ targets in the spatial domain. Constraint \eqref{eq_P_e} is the total bandwidth budget. Problem ($\mathrm{P1}$) is a mixed-integer nonconvex program that is challenging to solve directly.
In the next subsection, we develop a penalty-based SCA algorithm with SDR and Dinkelbach’s method, which handles the binary schedule, the nonconvex beamforming constraints and the fractional objective to obtain a feasible solution of (P1) in polynomial time.
\par\vspace{-12pt}

\subsection{Proposed Solution}
For notational simplicity, the round index is omitted in this subsection. The solution proceeds in three steps: the relaxed problem is first reformulated as a convex-fractional program, the relaxed schedule is then driven toward binary values by a penalty handled through SCA and Dinkelbach’s method, and finally a binary schedule with rank-one beamformers is recovered from the relaxed solution.

\subsubsection{Problem Reformulation} The objective \eqref{eq_optimization_objective} can be rewritten as
\begin{small}
\begin{equation}
\label{eq_optimization_objective_2}
    \Theta^{(t)} = \frac{\sum_{k=1}^K \frac{\Big[\sum_{j=1}^J \Big| D_{k,j} + \rho_k a_{k,j}T_{s,k} - D_k^{(t+1)}/J \Big |  \Big]^2}{D_k^{(t+1)}}+\frac{K \sigma^2}{g_\text{max}^2}}{\sum_{k=1}^K D_k^{(t+1)}}.
\end{equation}
\end{small} We introduce an auxiliary variable satisfying
\begin{equation}
\label{eq_auxiliary_constraint}
    z_{k,j} \geq | D_{k,j} + \rho_k a_{k,j}T_{s,k} - D_{k}^{(t+1)} /J |, \quad \forall k,j,
\end{equation}
and replace the numerator of \eqref{eq_optimization_objective_2} by $\sum_k (\sum_j z_{k,j})^2 / D_k^{(t+1)} + K \sigma^2/g_\text{max}^2$, which is convex in $(\mathbf{a}, \mathbf{z})$. Since the objective is nondecreasing in each $z_{k,j} \geq 0$, the optimum satisfies $z_{k,j} = |D_{k,j} + \rho_k a_{k,j}T_{s,k} - D_{k}^{(t+1)} /J|$. Let $\mathbf{R}_{c,k}=\mathbf{w}_{c,k}\mathbf{w}_{c,k}^H$ and $\mathbf{R}_{s,k}=\mathbf{W}_{s,k}\mathbf{W}_{s,k}^H$. The power constraint \eqref{eq_power_constraint} and the sensing constraint \eqref{eq_sensing_snr_constraint} become
\begin{small}
\begin{equation}
\begin{aligned}
\label{eq_sensing_constraint_2}
    \mathbf{\alpha}^H(\theta_{k,j})(\mathbf{R}_{c,k}+\mathbf{R}_{s,k}) \mathbf{\alpha}(\theta_{k,j}) &\geq \frac{a_{k,j}\gamma_\text{th} \sigma_s^2}{| \beta_{k,j} |^2 N_t}, \quad \forall k, j,\\ 
    \text{tr}\big(\mathbf{R}_{c,k}+\mathbf{R}_{s,k} \big) &\leq P_k^\text{max}, \quad \forall k,
\end{aligned}
\end{equation}
\end{small}Considering the receiver complexity, we assume that the BS adopts maximum-ratio combining (MRC) for uplink model decoding, i.e., $\mathbf{u}_k=\mathbf{H_k \mathbf{w}_{c,k}/\| H_k \mathbf{w}_{c,k}\|}$.
Under MRC and sensing-interference cancellation, the upload constraint is
\begin{small}
\begin{equation}
\label{eq_upload_constraint_2}
    \frac{Z(w)}{T_{s,k}}\le B_k\log_2\Big(1+\frac{\text{tr}\big(\mathbf{H}_k^H\mathbf{H}_k\mathbf{R}_{c,k}\big)}{B_kN_0}\Big),\ \ \forall k,
\end{equation}
\end{small}whose right-hand side is the perspective of a concave function and hence jointly concave in $(B_k,\mathbf{R}_{c,k})$. Dropping the rank-one constraint on $\mathbf{R}_{c,k}$ by semidefinite relaxation (SDR) 
\cite{luo2010semidefinite} and relaxing \eqref{eq_P_f} to $[0, 1]$ gives
\begin{small}
\begin{subequations}\label{eq_P_2}
\begin{align}
(\mathrm{P2}):\quad
\min_{\substack{\mathbf{a}, \mathbf{B}, \mathbf{z}\\
                \{\mathbf{R}_{c,k},\mathbf{R}_{s,k}\}}}\  &\frac{\sum_{k=1}^K \frac{(\sum_{j=1}^J z_{k,j})^2}{D_k^{(t+1)}}+\frac{K\sigma^2}{g_\text{max}^2}}{\sum_{k=1}^K D_k^{(t+1)}} \label{eq_P2_obj}\\
\text{s.t.}\quad
& \eqref{eq_P_c}-\eqref{eq_P_e}, \eqref{eq_auxiliary_constraint}-\eqref{eq_upload_constraint_2}, \label{eq_P2_a}\\
& 0 \leq a_{k,j} \leq 1, \quad \forall k, j, \label{eq_P2_b}\\
& B_k > 0, \quad \forall k,  \label{eq_P2_c}\\
& \mathbf{R}_{c,k} \succeq 0, \mathbf{R}_{s,k} \succeq 0, \quad \forall k, \label{eq_P2_d}
\end{align}
\end{subequations}
\end{small}All constraints of (P2) are convex and its objective is the ratio of a convex function to a positive affine function, so that (P2) is a convex-fractional program whose optimal value lower-bounds that of (P1).

\subsubsection{SCA-Based Solution With Dinkelbach's Method} To drive the relaxed schedule toward binary values, we introduce the penalty $\epsilon^{-1}\sum_{k,j}a_{k,j}(1-a_{k,j})$ with $\epsilon > 0$ to the numerator of \eqref{eq_P2_obj}. This penalty is nonnegative on $[0,1]$ and vanishes at binary points. Since $a_{k,j}(1-a_{k,j})$ is concave, its first-order Taylor expansion at the current iterate $a_{k,j}(i)$ of the $i$-th SCA iteration gives the global upper bound
\begin{small}
\begin{equation}
\label{eq_taylor}
    a_{k,j}(1-a_{k,j})\le\big(1-2a_{k,j}(i)\big)a_{k,j}+a_{k,j}^2(i).
\end{equation}
\end{small}By plugging \eqref{eq_taylor} into the penalized objective, the surrogate problem solved at the $i$-th iteration is
\begin{small}
\begin{equation}\label{eq_P_3}
\begin{aligned}
(\mathrm{P3}):
\min\  &\frac{1}{\displaystyle\sum_{k}D_k^{(t+1)}}\Big[ \displaystyle\sum_{k}\frac{\big(\sum_{j}z_{k,j}\big)^2}{D_k^{(t+1)}}+ \frac{K\sigma^2}{g_{\text{max}}^2} \\
&+ \frac{1}{\epsilon}\sum_{k,j}\Big[\big(1-2a_{k,j}(i)\big)a_{k,j}+a_{k,j}^2(i)\Big] \Big] 
\end{aligned}
\end{equation}
\end{small}subject to \eqref{eq_P2_a}-\eqref{eq_P2_d}. Problem (P3) has a convex numerator and a positive affine denominator and is solved by Dinkelbach's method \cite{dinkelbach1967nonlinear}: for a given $\lambda\ge0$, we solve the convex problem
\begin{small}
\begin{equation}
\begin{aligned}
(\mathrm{P4}):\ \min\ &\sum_{k}\frac{\big(\sum_{j}z_{k,j}\big)^2}{D_k^{(t+1)}}+\frac{1}{\epsilon}\sum_{k,j} \Big[  \big(1-2a_{k,j}(i)\big)a_{k,j} \\ 
&+ a_{k,j}^2(i) \Big] -\lambda\sum_{k}D_k^{(t+1)} + \frac{K\sigma^2}{g_\text{max}^2},
\end{aligned}
\end{equation}
\end{small}subject to \eqref{eq_P2_a}-\eqref{eq_P2_d}. The parameter $\lambda$ is initialized to the value of (P3) at the current feasible iterate. Dinkelbach’s method then alternates between solving (P4) for fixed $\lambda$ and updating $\lambda$ by evaluating the fractional objective in (P3) at the resulting solution, until the optimal value of (P4) vanishes.
Problem (P4) is a convex conic program and can be efficiently solved using optimization solvers, e.g., CVX \cite{grant2014cvx}. The solution of (P3) provides the iterate $a_{k,j}(i+1)$ of the next iteration.
When \eqref{eq_auxiliary_constraint} holds with equality, the data-dependent term for device $k$ in (P4) can be written as $D_k^{(t+1)}[(\delta_k^{(t+1)})^2 - \lambda]$. For fixed $\lambda$ and local class proportions, this term is strictly decreasing in $D_k^{(t+1)}$ when $(\delta_k^{(t+1)})^2 < \lambda$ and nondecreasing otherwise. This motivates the scheduler to collect additional samples at devices with more balanced class distributions, so that their local updates receive larger weight in the next round of aggregation.

\subsubsection{Binary Recovery} A feasible continuous initial point is obtained by solving the feasibility problem associated with (P2). For each fixed $\epsilon$, the SCA iterations continue until the penalized objective stabilizes or the prescribed iteration limit $I_\text{max}$ is reached. Let $\bar{\mathbf{a}}$ denote the resulting relaxed schedule. A binary schedule is recovered through
\begin{small}
\begin{equation}
\label{eq_binary_recovery}
    \min_{\mathbf{a}}\ \sum_{k,j}\big(1-2\bar a_{k,j}\big)a_{k,j}\quad\text{s.t.}\ \eqref{eq_P_c},\ \eqref{eq_P_d},\ 0 \le a_{k,j}\le 1,
\end{equation}
\end{small}which rounds each $\bar a_{k,j}$ to the nearest integer subject to coverage and array capacity. The constraint matrix of \eqref{eq_binary_recovery} is unimodular, so the optimal solution is binary. Given the recovered $\mathbf{a}$, problem (P2) reduces to a convex feasibility problem.
Constraints \eqref{eq_P_c} and \eqref{eq_P_d} are preserved exactly by \eqref{eq_binary_recovery}, and the remaining constraints are verified through this feasibility problem. If a device cannot meet them, that assignment is excluded from \eqref{eq_binary_recovery} by an additional linear constraint and \eqref{eq_binary_recovery} is re-solved.
If the resulting $\mathbf{R}_{c,k}$ is not rank-one, a rank-one $\mathbf{w}_{c,k}$ is obtained by Gaussian randomization \cite{luo2010semidefinite}. For each direction, the communication power and sensing covariance are re-optimized to maximize the received communication power. Finally, with $\mathbf{a}$ and the beamformers fixed, bandwidths are re-optimized by solving (P2), which restores \eqref{eq_P_b} for the rank-one beamformers. The penalty parameter $\epsilon$ is then decreased and the procedure is repeated from the current point until $\max_{k,j}\bar a_{k,j}(1-\bar a_{k,j})$ falls below a tolerance, and the best feasible solution of (P1) encountered is retained. The overall procedure is summarized in \textbf{Algorithm 1}.

For a fixed $\epsilon$, the objective of the penalized problem is nonincreasing over the SCA iterations, since \eqref{eq_taylor} is tight at the local point and (P3) is solved to optimality by Dinkelbach's method. According to \cite{sun2016majorization}, the SCA converges to a KKT point of the penalized problem. The computational complexity of \textbf{Algorithm 1} is dominated by solving (P4), which involves $2K$ semidefinite blocks of size $N_t$ and $O(KJ)$ scalar variables and has an interior-point complexity of $O((KN_t^2 + KJ)^{3.5})$ per instance \cite{luo2010semidefinite}.

\begin{algorithm}
\caption{HASP for ISAC-FL}\label{alg:alg1}
\footnotesize
\begin{algorithmic}[1]
\STATE \textbf{Input:} $i=0$, $\epsilon$, and a feasible point of (P2) with schedule $\mathbf{a}(0)$.
\REPEAT
\REPEAT
\STATE Recast (P2) as (P3) by \eqref{eq_taylor} at $\mathbf{a}(i)$.
\STATE Solve (P3) by Dinkelbach's method \cite{dinkelbach1967nonlinear} with each step solving (P4).
\STATE $i\leftarrow i+1$.
\UNTIL{the objective of (P3) converges or $i=I_{\max}$}
\STATE Recover $\mathbf{a}$ by \eqref{eq_binary_recovery}; solve (P2) with $\mathbf{a}$ fixed.
\STATE Recover $\mathbf{w}_{c,k}$, $\mathbf{W}_{s,k}$ by randomization; 
\STATE Re-solve (P2) over $\mathbf{B}$ with the recovered beamformers; record the solution if it improves \eqref{eq_optimization_objective}.
\STATE $\epsilon\leftarrow\chi\epsilon$ with $0<\chi<1$.
\UNTIL{$\max_{k,j}\bar a_{k,j}(1-\bar a_{k,j})\le\varepsilon_{\mathrm{bin}}$}
\STATE \textbf{Output:} $\mathbf{a}$, $\mathbf{B}$, $\{\mathbf{w}_{c,k},\mathbf{W}_{s,k}\}$.
\end{algorithmic}
\end{algorithm}

\begin{table}[!ht]
\caption{System parameters\label{tab:parameters}}
\centering
\scalebox{0.8}{
\begin{tabular}{|c|c|c|c|}
\hline
Parameter & Value & Parameter & Value \\
\hline
$P^\text{max}$ & $20$ dBm & $B$ & $2$ MHz \\
\hline
$N_0$ & $-174$ dBm/Hz & $\sigma_s^2$ & $-110$ dBm\\
\hline
$\gamma_\text{th}$ & $10$ dB & $\rho_k$ & $[24, 36]$ $\text{s}^{-1}$\\
\hline
$\tau^\text{max}$ & $3$ s & $Z(w)$ & $5.70$ Mbit\\
\hline
$f_k$ & $[1,2]$ GHz & RCS & $1$ $\text{m}^2$\\
\hline
\end{tabular}}
\vspace{-0.4cm}
\end{table}

\begin{figure}[!t]
\setlength{\abovecaptionskip}{-0.1cm}
\centering
\includegraphics[scale=0.8]{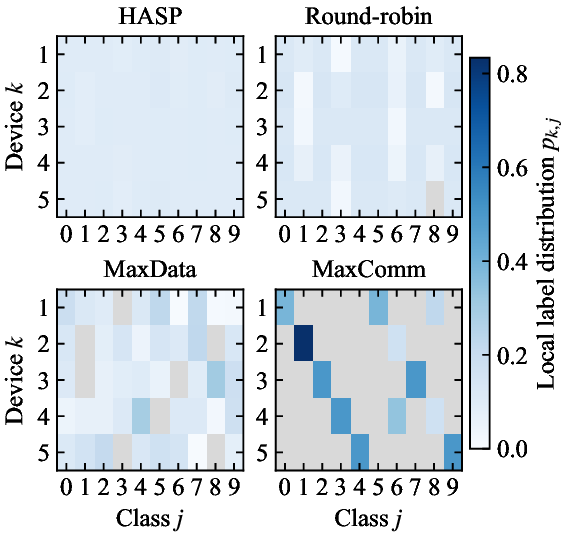}
\caption{Local label distribution $p_{k,j}$ of each device after the last round under the four schedulers on FMNIST. $K=5$, $\gamma_\text{th}=10$ dB. The colour depth indicates the proportion of class $j$ samples at device $k$: a uniform colour along a row corresponds to a class-balanced local dataset, whereas dark and grey cells indicate dominant and missing classes, respectively.}
\label{fig_composition}
\vspace{-12pt}
\end{figure}

\begin{figure}[!t]
\setlength{\abovecaptionskip}{-0.1cm}
\centering
\includegraphics[scale=0.6]{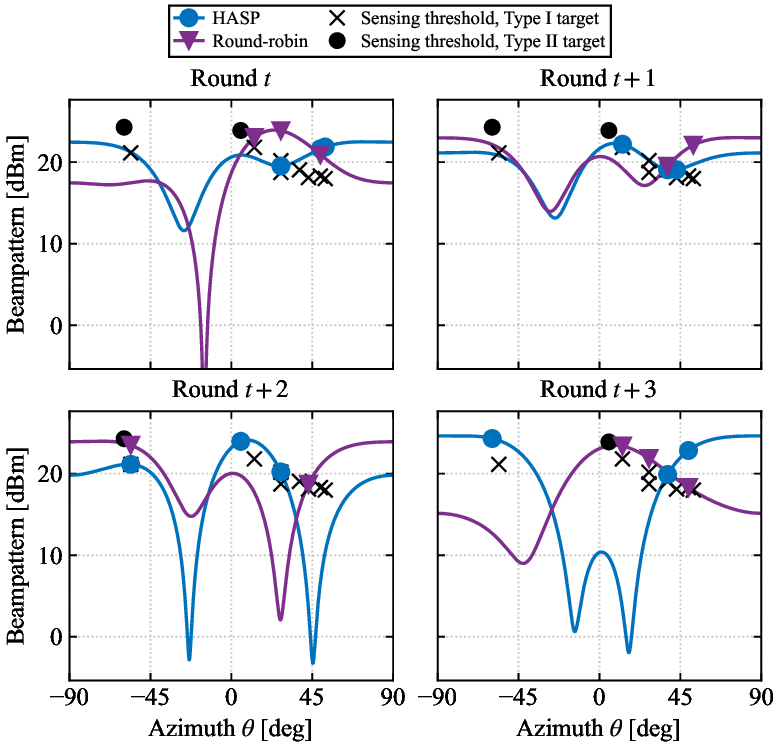}
\caption{Transmit beampattern of one device over four consecutive rounds under HASP and RR. Filled markers: the targets sensed by each scheduler in that round; black markers: the sensing threshold of each target of the device, with crosses for Type I targets and dots for Type II targets.  $\gamma_\text{th}=10$ dB.}
\label{fig_beampattern}
\vspace{-12pt}
\end{figure}

\begin{figure*}[!ht]
\setlength{\abovecaptionskip}{0.cm}
\centering
\subfigure[Training loss versus global round.]{\includegraphics[scale=0.6]{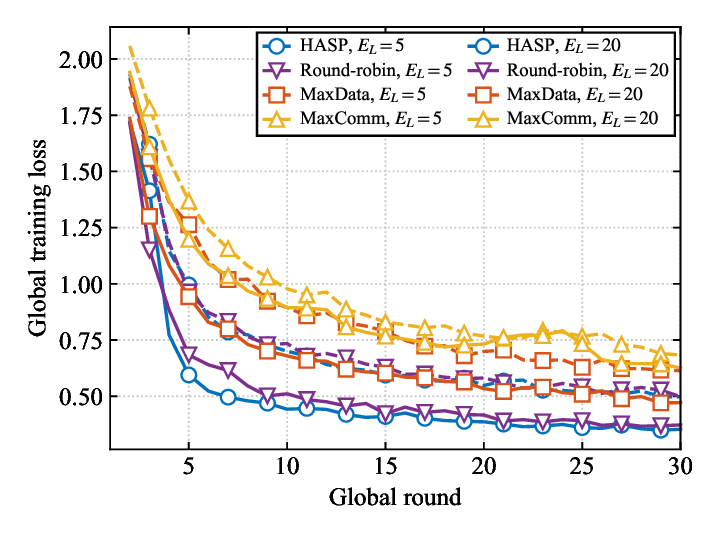}%
\label{fig_loss_EL}}
\hfil
\subfigure[Test accuracy versus global round.]{\includegraphics[scale=0.6]{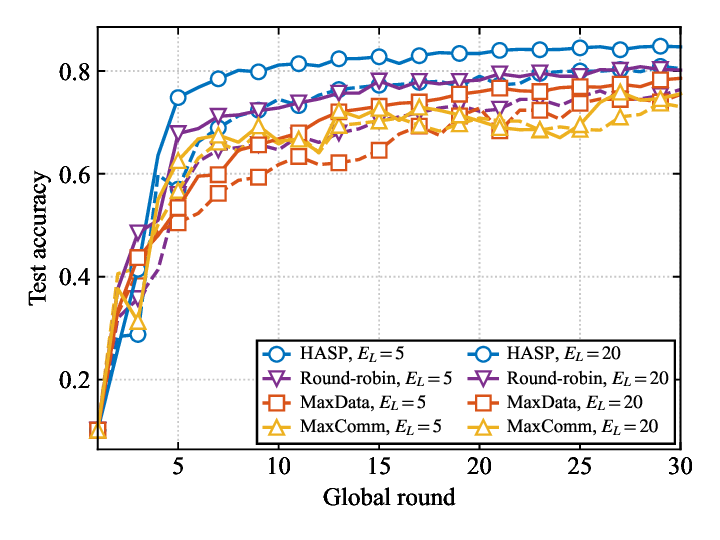}%
\label{fig_acc_EL}}
\caption{Performance comparison among different schemes on the FMNIST dataset using MLP. $K=5$, $\gamma_\text{th}=10$ dB, $E_L=5, 20$.}
\label{fig_loss_acc_EL}
\vspace{-12pt}
\end{figure*}

\begin{figure*}[!ht]
\setlength{\abovecaptionskip}{0.cm}
\centering
\subfigure[Training loss versus global round.]{\includegraphics[scale=0.6]{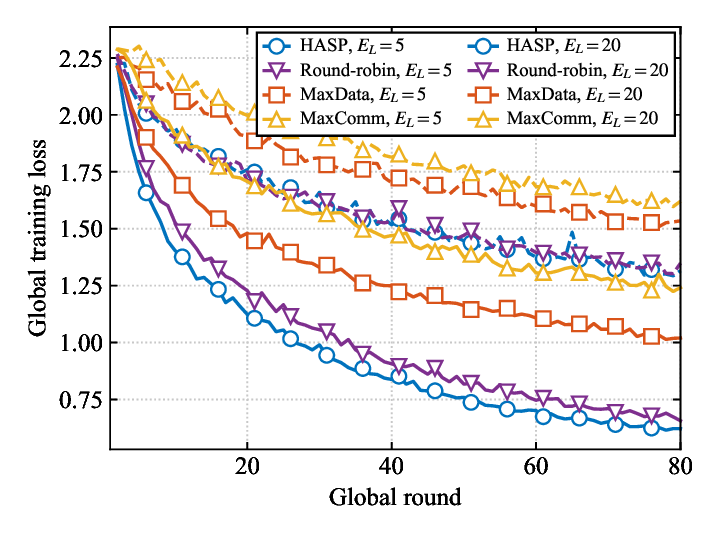}%
\label{fig_loss_EL_cifar}}
\hfil
\subfigure[Test accuracy versus global round.]{\includegraphics[scale=0.6]{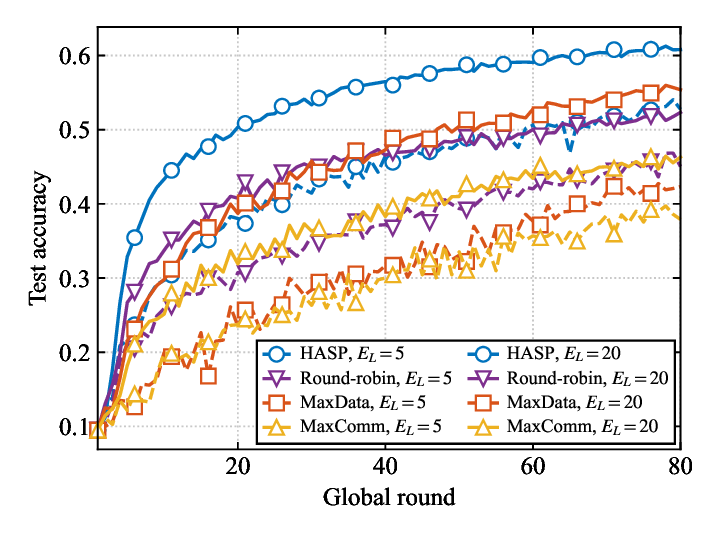}%
\label{fig_acc_EL_cifar}}
\caption{Performance comparison among different schemes on the CIFAR-10 dataset using CNN. $K=5$, $\gamma_\text{th}=10$ dB, $E_L=5, 20$.}
\label{fig_loss_acc_EL_cifar}
\vspace{-12pt}
\end{figure*}

\section{Numerical Results}
\label{sec_results}
\subsection{Simulation Setup}
We consider $K=5$ devices with $N_t=3$ transmit antennas each, located at distances uniformly distributed between $200$ m to $600$ m from a BS with $M_t=8$ antennas, and $J=10$ target classes, one target per class in the field of view of every device at azimuth within $[-60^{\circ}, 60^{\circ}]$. To reflect practical deployments, the targets are heterogeneous in their sensing cost: for most of them the sensing constraint can be satisfied at low transmit power, whereas a few targets are located farther from the majority of devices and require substantially more power to meet the same constraint. The remaining parameters are listed in Table \ref{tab:parameters}.
Since public radar datasets are scarce, we evaluate HASP on the FMNIST and CIFAR-10 datasets. 
This follows the common practice in \cite{hu2025differentially, du2025flisc}, where the learning performance is evaluated on image classification benchmarks, and the sensing process determines the samples collected into the local datasets. In our framework, the samples of class $j$ play the role of the data sensed from the class-$j$ target. The sensing schedule determines which classes and how many samples each device acquires in each round. 

For FMNIST, the devices train a fully connected multilayer perceptron (MLP) with two hidden layers of 200 and 100 neurons followed by the ReLU activation function. For CIFAR-10, the adopted model is a convolutional neural network (CNN) composed of two $5 \times 5$ convolution layers with $16$ and $32$ output channels, each followed by ReLU and $2 \times 2$ max-pooling, and two fully connected layers of sizes $800 \times 128$ and $128 \times 10$. We apply the cross-entropy loss and SGD with learning rate $\eta=0.1$ on mini-batches of $b=256$ samples drawn from the current local dataset. To isolate the effect of data heterogeneity and the gain of sensing scheduling, we compare our approach HASP with the following schedulers that operate under identical physical constraints:
\begin{itemize}
    \item \textit{Round-Robin (RR)}: We apply the round-robin policy in \cite{yang2019scheduling} to sensing as a heuristic counterpart of HASP, where each device rotates through the classes in a fixed order, so that all classes are sensed with equal frequency.
    \item \textit{MaxData}: We adopt the data-volume objective in \cite{du2025flisc, jiang2026}, which maximizes the total number of sensed samples regardless of the class distribution, under the same latency and power constraints. The schedule is obtained with the penalty-SCA procedure with the objective replaced by $\sum_k D_k^{(t+1)}$.
    \item \textit{MaxComm}: We follow the communication-oriented resource allocation of \cite{chen2020joint}, which allocates the wireless resources to the model upload and sensing is reduced to the coverage requirement.
    \vspace{-3pt}
\end{itemize}

\begin{figure}[!ht]
\setlength{\abovecaptionskip}{0.cm}
\centering
\subfigure[FMNIST.]{
\includegraphics[scale=0.6]{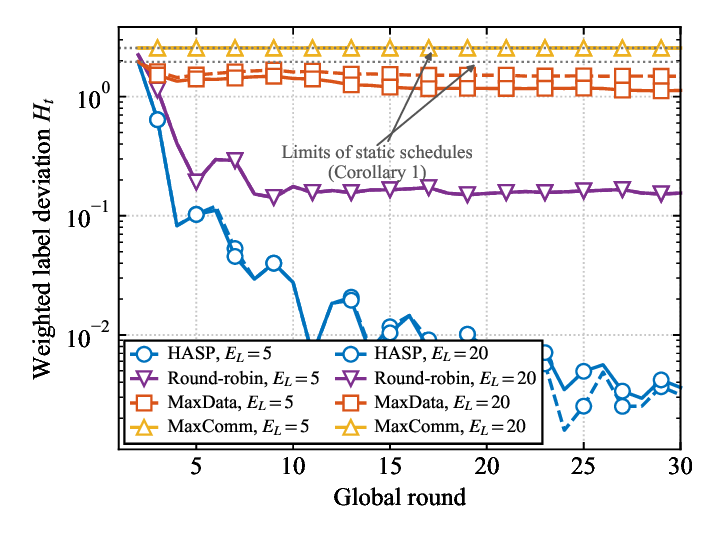}%
\label{fig_Ht_fmnist}
} \\
\subfigure[CIFAR-10.]{\includegraphics[scale=0.6]{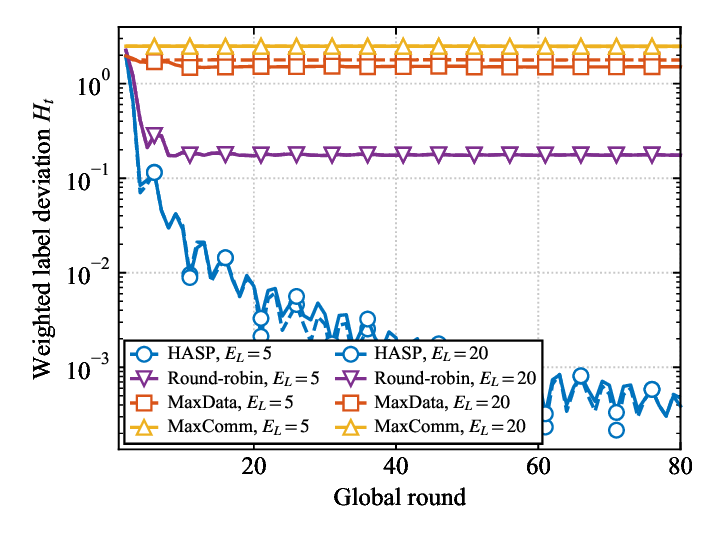}%
\label{fig_Ht_cifar}}
\caption{Weighted label deviation $H_t$ versus the global round on (a) FMNIST and (b) CIFAR-10. $K=5$, $\gamma_\text{th}=10$ dB, $E_L=5, 20$.}
\label{fig_Ht}
\vspace{-18pt}
\end{figure}

\subsection{Simulation Results}
\vspace{-3pt}
\label{sec_simulation_results}

We first demonstrate how the schedulers shape the local datasets, then compare the resulting learning performance.
Fig. \ref{fig_composition} shows the local label distribution that each scheduler has built by the last round. With HASP, every device holds all $J$ classes in nearly equal shares. Although a device cannot cover all classes within one round, the subsequent rounds are scheduled according to the current channel conditions, so that the missing classes are acquired and every class is eventually covered at every device. RR also spreads the sensed samples evenly over the classes it can reach, but each device cannot acquire the classes whose targets require more resources than it can afford, which leaves the grey cells and the residual deviation of about $0.15$. MaxData concentrates the samples of each device on the targets with the best sensing quality, so that a few classes dominate the local dataset while several are absent. Note that all four schemes satisfy the coverage constraint, the differences lie entirely in the composition of the individual local datasets, which is what governs the local model drift in Theorem 1.

In practice, the targets differ in the power that their sensing constraint requires, and this difference is what makes the schedule matter.
We therefore distinguish two types of targets from the viewpoint of a device: Type I targets, whose sensing constraint can be met at low cost, are located at about 60 m in our setup, whereas Type II targets are power-demanding and located at about 80 m. Fig.~\ref{fig_beampattern} shows the beampattern of a device with two Type II targets over four consecutive rounds, i.e., one rotation period of RR. Both schedulers steer one beam per sensed target, and the beams meet the sensing thresholds exactly. HASP enables the device to cover all $J$ classes within the four rounds, including the two Type II targets, each of which it serves by pairing it with Type I targets in nearby directions. RR follows its fixed rotation, but a Type II target cannot meet the sensing constraint together with the other two targets of the same block within the power budget, so this device never senses the corresponding class.

Fig. \ref{fig_loss_acc_EL} compares the performance of the schedulers on the FMNIST dataset with $E_L=5$ and $E_L=20$. HASP achieves the lowest global training loss and the highest test accuracy, whereas MaxData and MaxComm schemes exhibit the slowest convergence. With $E_L=20$, the accuracy of HASP has reached $0.82$ after ten rounds, whereas the baselines remain between $0.66$ and $0.72$. The benefit of local computation depends on the schedule. Increasing $E_L$ from $5$ to $20$ reduces the final loss of HASP and RR by about $30\%$, but by only $22\%$ for MaxData and $9\%$ for MaxComm. This observation is consistent with Theorem 1, in which the term containing $H_t$ is scaled by $E_L$ and suggests additional local steps can amplify the local-model drift induced by unbalanced local data, so that longer local computation is beneficial only when $H_t$ is small.
The same comparison on the CIFAR-10 dataset is presented in Fig. \ref{fig_loss_acc_EL_cifar}. HASP still outperforms the best baseline by approximately $6\%$ for both values of $E_L$ and establishes the advantage within the first ten rounds. For CIFAR-10, the more complex task places a much higher demand on the volume of data, which affects the results in two respects. First, additional local computation now benefits all schedulers, since the optimization term of Theorem 1 dominates the drift term before the models reach their optimum. Second, the ranking among the baselines is no longer determined by $H_t$ alone, as MaxData exceeds the accuracy of RR at $E_L=20$ by collecting the most samples. HASP remains the optimal, as the objective rewards the data volume through the finite-sample term $K\sigma^2 / D^{(t)}$ while keeping class distribution balanced.

Fig. \ref{fig_Ht} shows that HASP reduces $H_t$ below $10^{-2}$ within ten rounds on FMNIST and to approximately $10^{-3}$ on CIFAR-10. Under RR, $H_t$ initially oscillates with the $\lceil J/N_t\rceil$ round rotation and settles near 0.15 because infeasible sensing assignments are dropped. MaxData and MaxComm maintain $H_t$ near 1.4 and 2.56, respectively. The latter agrees with the static-schedule limit $H_\infty = [2(1-2/J)]^2$ in Corollary 1.

\begin{figure}[!t]
\setlength{\abovecaptionskip}{0.cm}
\centering
\subfigure[FMNIST.]{
\includegraphics[scale=0.6] {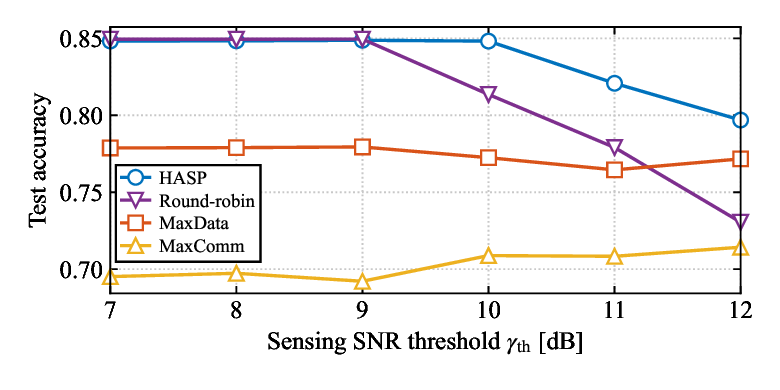}%
\label{fig_gamma_fmnist}
} \\
\subfigure[CIFAR-10.]{\includegraphics[scale=0.6]{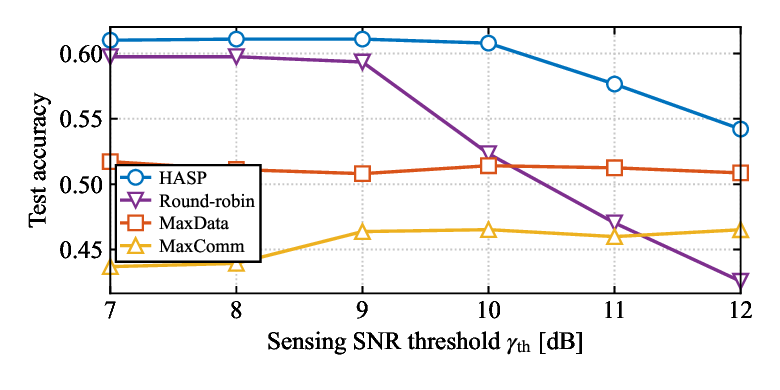}%
\label{fig_gamma_cifar}}
\caption{Test accuracy versus the sensing SNR threshold $\gamma_\text{th}$ on (a) FMNIST and (b) CIFAR-10. $K=5$, $E_L=20$.}
\label{fig_gamma}
\vspace{-12pt}
\end{figure}

Fig. \ref{fig_gamma} presents the test accuracy versus the sensing SNR threshold $\gamma_\text{th}$. The results expose the tradeoff between sensing and communication embedded in (P1), as a higher threshold $\gamma_\text{th}$ raises the power required per illuminated target, which diverts transmit power from the upload and must be compensated by larger bandwidth, so that fewer targets can be served per device under the same latency constraint. For $\gamma_\text{th} \leq 9$ dB, the sensing constraint can be easily satisfied under the considered system configuration, RR covers all targets through rotation and attains the accuracy of HASP. For larger thresholds, some targets demand more resources than most devices can afford to meet the constraint and can be sensed only by the nearer devices. In this case, some classes remain uncovered in an increasing number of rounds and the accuracy of RR decreases to $0.78$ on FMNIST and $0.47$ on CIFAR-10, whereas HASP reassigns these classes to the devices that can sense them and retains $0.85$ at $10$ dB and $0.82$ at $11$ dB. MaxData and MaxComm are insensitive to the threshold because their schedules never involve the demanding targets, both of which remain feasible over the whole range, and their accuracy stays around the values decided by their label deviation. The gain of HASP is therefore largest in the regime where the sensing constraint is tight but still satisfiable.
\par\vspace{-9pt}


\section{Conclusion}
\vspace{-6pt}
\label{sec_conclusion}
This paper has studied federated learning over an ISAC network in which each device senses surrounding targets to acquire training samples of the corresponding classes, and the sensing schedule controls the label deviation and heterogeneity of the acquired data. We derived a convergence bound in terms of the data heterogeneity, which shows how the sensing policy affects the convergence of training, and on this basis formulated a per-round scheduling problem that jointly optimizes the sensing schedule, beamforming, and bandwidths. The problem is then solved by a penalty-based SCA algorithm with Dinkelbach’s method. Numerical results on FMNIST and CIFAR-10 demonstrated that HASP drives the label deviation to nearly zero, and outperforms all baselines in accuracy and convergence with a gain that grows with the number of local steps. Future work includes sensing with uncertain target classes, decentralized federated learning without a central server, and unsupervised learning on sensed data, for which the heterogeneity measure needs to be redefined.
\vspace{-6pt}

\section*{Appendix A: \textsc{Proof of Theorem 1}}
By recursively applying the local SGD update in \eqref{eq_sgd_update}, the local model obtained by device $k$ after $E_L$ local iterations can be written as
\begin{small}
\begin{equation}
    w_{k, E_L}^{(t)} = w^{(t)} - \eta_t \sum_{i=0}^{E_L-1} \nabla F_k^{(t)} \big(w_{k,i}^{(t)}; \xi_{k,i}^{(t)} \big).
\end{equation}
\end{small}Substituting the above expression into the aggregation rule in \eqref{eq_fedavg_aggregation}, we obtain $w^{(t+1)} = w^{(t)} - \eta_t E_L \bar{g}^{(t)}$,
where
\begin{small}
\begin{equation}
    \bar{g}^{(t)} = \frac{1}{E_L} \sum_{i=0}^{E_L-1}\sum_{k=1}^K \frac{D_k^{(t)}}{D^{(t)}} \nabla F_k^{(t)}\big(w_{k,i}^{(t)}; \xi_{k,i}^{(t)} \big)
\end{equation}
\end{small}denotes the average stochastic gradient used in global round $t$. We decompose $\bar{g}^{(t)}$ into the average full local gradient and aggregated stochastic gradient noise as
\begin{small}
\begin{equation}
\label{eq_th1_4}
    \begin{aligned}
        \bar{g}^{(t)} &= \frac{1}{E_L} \sum_{i=0}^{E_L-1}\sum_{k=1}^K \frac{D_k^{(t)}}{D^{(t)}} \nabla F_k^{(t)}\big(w_{k,i}^{(t)} \big) \\
        &+ \frac{1}{E_L} \sum_{i=0}^{E_L-1}\sum_{k=1}^K \frac{D_k^{(t)}}{D^{(t)}} \Big[  \nabla F_k^{(t)}\big(w_{k,i}^{(t)}; \xi_{k,i}^{(t)} \big) - \nabla F_k^{(t)}\big(w_{k,i}^{(t)} \big) \Big].
    \end{aligned}
\end{equation}
\end{small}According to the unbiasedness condition and the law of total expectation, we have
\begin{small}
\begin{equation}
\label{eq_th1_5}
    \mathbb{E} \Bigg[\frac{1}{E_L} \sum_{i=0}^{E_L-1}\sum_{k=1}^K \frac{D_k^{(t)}}{D^{(t)}} \Big[  \nabla F_k^{(t)}\big(w_{k,i}^{(t)}; \xi_{k,i}^{(t)} \big) - \nabla F_k^{(t)}\big(w_{k,i}^{(t)} \big) \Big] \Bigg] = 0.
\end{equation}
\end{small}Moreover, by the convexity of the squared norm and the bounded-variance condition
\begin{small}
\begin{equation}
\label{eq_th1_6}
    \begin{aligned}
        &\mathbb{E} \Bigg[ \Bigg \| \frac{1}{E_L} \sum_{i=0}^{E_L-1}\sum_{k=1}^K \frac{D_k^{(t)}}{D^{(t)}} \Big[  \nabla F_k^{(t)}\big(w_{k,i}^{(t)}; \xi_{k,i}^{(t)} \big) - \nabla F_k^{(t)}\big(w_{k,i}^{(t)} \big) \Big] \Bigg \|^2 \Bigg] \\
        &\leq \frac{1}{E_L} \sum_{i=0}^{E_L-1}\sum_{k=1}^K \frac{D_k^{(t)}}{D^{(t)}} \mathbb{E} \Bigg[ \Bigg \| \nabla F_k^{(t)}\big(w_{k,i}^{(t)}; \xi_{k,i}^{(t)} \big) - \nabla F_k^{(t)}\big(w_{k,i}^{(t)} \big)  \Bigg \|^2 \Bigg] \\
        &\leq \sum_{k=1}^K \frac{D_k^{(t)}}{D^{(t)}} \frac{\sigma^2}{b_k} = V_t.
    \end{aligned}
\end{equation}
\end{small}We next decompose the average full local gradient as
\begin{small}
\begin{equation}
\label{eq_th1_7}
    \begin{aligned}
        &\frac{1}{E_L} \sum_{i=0}^{E_L-1}\sum_{k=1}^K \frac{D_k^{(t)}}{D^{(t)}} \nabla F_k^{(t)}\big(w_{k,i}^{(t)} \big) = \nabla F \big(w^{(t)} \big) \\
        & + \sum_{k=1}^K  \frac{D_k^{(t)}}{D^{(t)}} \Big[\nabla F_k^{(t)}\big(w^{(t)} \big) - \nabla F\big(w^{(t)} \big) \Big] \\
        & + \frac{1}{E_L} \sum_{i=0}^{E_L-1}\sum_{k=1}^K \frac{D_k^{(t)}}{D^{(t)}}  \Big[ \nabla F_k^{(t)}\big(w_{k,i}^{(t)} \big) - \nabla F_k^{(t)}\big(w^{(t)} \big)   \Big].
    \end{aligned}
\end{equation}
\end{small}By the convexity of the squared norm and Lemma \ref{lemma_gradient_deviation},
\vspace{-3pt}
\begin{small}
\begin{equation}
\label{eq_th1_8}
    \begin{aligned}
        &\Big \| \sum_{k=1}^K  \frac{D_k^{(t)}}{D^{(t)}} \Big[\nabla F_k^{(t)}\big(w^{(t)} \big) - \nabla F\big(w^{(t)} \big) \Big] \Big \|^2 \\
        &\leq \sum_{k=1}^K \frac{D_k^{(t)}}{D^{(t)}} \Big \| \nabla F_k^{(t)}\big(w^{(t)} \big) - \nabla F\big(w^{(t)} \big) \Big \|^2 \\
        &\leq \sum_{k=1}^K \frac{D_k^{(t)}}{D^{(t)}} \Big [2g_\text{max}^2\Big(\delta_k^{(t)} \Big)^2 + \frac{2\sigma^2}{D_k^{(t)}} \Big] = 2g_\text{max}^2 H_t + \frac{2K\sigma^2}{D^{(t)}}
    \end{aligned}
\end{equation}
\end{small}The learning rate condition gives $\eta_t E_L \leq \frac{1}{10L}$, and it follows that $3 L^2 \eta_t^2 E_L^2 \leq \frac{1}{2}$.
Therefore, the learning-rate condition required by Lemma \ref{lemma_local_model_deviation} in Appendix B is satisfied, and \eqref{eq_lemma_2_1} holds.
We now analyze the decrease of the fixed global objective in a single round. By the $L$-smoothness of $F\big(w \big)$ and the global update, we have
\begin{equation}
\label{eq_th1_10}
    \begin{aligned}
        F\big(w^{(t+1)} \big) &\leq F \big(w^{(t)} \big) - \eta_t E_L \Big\langle \nabla F\big(w^{(t)} \big), \bar{g}^{(t)} \Big \rangle \\
        &+ \frac{L \eta_t^2 E_L^2}{2} \big \| \bar{g}^{(t)}\big \|^2.
    \end{aligned}
\end{equation}
Taking the conditional expectation and using the decomposition in \eqref{eq_th1_4}, together with \eqref{eq_th1_5} gives
\begin{small}
\begin{equation}
\label{eq_th1_11}
    \begin{aligned}
        &\mathbb{E} \Big[F\big(w^{(t+1)} \big)  \Big] \leq F \big(w^{(t)} \big) + \frac{5L \eta_t^2 E_L^2}{9}V_t \\ 
        &- \eta_t E_L \mathbb{E} \Big[ \Big \langle \nabla F\big(w^{(t)}\big), \frac{1}{E_L} \sum_{i=0}^{E_L-1}\sum_{k=1}^K \frac{D_k^{(t)}}{D^{(t)}} \nabla F_k^{(t)}\big(w_{k,i}^{(t)} \big) \Big \rangle \Big] \\
        &+ 5L \eta_t^2 E_L^2 \mathbb{E} \Bigg[ \Big \| \frac{1}{E_L} \sum_{i=0}^{E_L-1}\sum_{k=1}^K \frac{D_k^{(t)}}{D^{(t)}} \nabla F_k^{(t)}\big(w_{k,i}^{(t)} \big) \Big \|^2 \Bigg],
    \end{aligned}
\end{equation}
\end{small}where the Young's inequality is applied to the quadratic term. To further bound the right-hand side of the above inequality, we combine the inner-product term and the quadratic term using the standard identity
\begin{small}
\begin{equation}
\label{eq_th1_12}
    \langle \mathbf{a}, \mathbf{b} \rangle = \frac{1}{2} \| \mathbf{a} \|^2 + \frac{1}{2} \| \mathbf{b} \|^2 - \frac{1}{2} \| \mathbf{a} - \mathbf{b} \|^2.
\end{equation}
\end{small}Applying \eqref{eq_th1_12} to \eqref{eq_th1_11}, we obtain
\begin{small}
\begin{equation}
\label{eq_th1_13}
    \begin{aligned}
        &- \eta_t E_L \mathbb{E} \Big[ \Big \langle \nabla F\big(w^{(t)}\big), \frac{1}{E_L} \sum_{i=0}^{E_L-1}\sum_{k=1}^K \frac{D_k^{(t)}}{D^{(t)}} \nabla F_k^{(t)}\big(w_{k,i}^{(t)} \big) \Big \rangle \Big] \\
        &+ 5L \eta_t^2 E_L^2 \mathbb{E} \Bigg[ \Big \| \frac{1}{E_L} \sum_{i=0}^{E_L-1}\sum_{k=1}^K \frac{D_k^{(t)}}{D^{(t)}} \nabla F_k^{(t)}\big(w_{k,i}^{(t)} \big) \Big \|^2 \Bigg] \\
        &\leq \frac{\eta_t E_L}{2} \mathbb{E}\Bigg[\Bigg \| \nabla F\big(w^{(t)} \big) - \frac{1}{E_L}\sum_{i=0}^{E_L-1}\sum_{k=1}^K \frac{D_k^{(t)}}{D^{(t)}} \nabla F_k^{(t)}\big(w_{k,i}^{(t)} \big) \Bigg \|^2 \Bigg] \\
        & -\frac{\eta_t E_L}{2} \Big \| \nabla F\big(w^{(t)} \big) \Big \|^2, 
    \end{aligned}
\end{equation}
\end{small}where the term with coefficient $\eta_t E_L \big(5L \eta_t E_L - \frac{1}{2}\big)$ has been omitted because it is non-positive under $L \eta_t E_L \leq \frac{1}{10}$. According to the decomposition in \eqref{eq_th1_7}, the remaining gradient gap consists of the label-deviation term and the local-model-drift term. Using $\| \mathbf{a} + \mathbf{b} \|^2 \leq \frac{7}{3}\| \mathbf{a} \|^2 + \frac{7}{4}\| \mathbf{b} \|^2$,
together with \eqref{eq_th1_8} and \eqref{eq_lemma_2_1}, we have
\begin{small}
\begin{equation}
\label{eq_th1_14}
    \begin{aligned}
        &\mathbb{E} \Bigg[\Bigg \| \nabla F\big(w^{(t)} \big) - \frac{1}{E_L}\sum_{i=0}^{E_L-1}\sum_{k=1}^K \frac{D_k^{(t)}}{D^{(t)}} \nabla F_k^{(t)}\big(w_{k,i}^{(t)} \big) \Bigg \|^2 \Bigg] \\
        &\leq \frac{14}{3}\big(g_\text{max}^2 H_t + \frac{K\sigma^2}{D^{(t)}}\big) + \frac{7}{4} \Big[6L^2 \eta_t^2 E_L^2 \Big \| \nabla F \big(w^{(t)} \big) \Big \|^2 \\
        &+ 12 L^2\eta_t^2 E_L^2 \big( g_\text{max}^2 H_t + \frac{K\sigma^2}{D^{(t)}}\big) + 2L^2 \eta_t^2 E_L^2 V_t\Big].
    \end{aligned}
\end{equation}
\end{small}Combining \eqref{eq_th1_11}, \eqref{eq_th1_13} and \eqref{eq_th1_14} yields
\begin{small}
\begin{equation}
\label{eq_th1_15}
    \begin{aligned}
        \mathbb{E} \Big[F\big(w^{t+1} \big) \Big] &\leq F\big(w^{(t)} \big) + L \eta_t^2 E_L^2 \Big(\frac{5}{9} + \frac{7}{4}L \eta_t E_L \Big) V_t \\
        &- \eta_t E_L \Big(\frac{1}{2} - \frac{21}{4}L^2 \eta_t^2 E_L^2 \Big) \Big \| \nabla F\big(w^{(t)} \big) \Big \|^2 \\
        &+ \eta_t E_L \Big(\frac{7}{3} + \frac{21}{2}L^2 \eta_t^2 E_L^2 \Big) \Big( g_\text{max}^2 H_t + \frac{K\sigma^2}{D^{(t)}} \Big). \\
    \end{aligned}
\end{equation}
\end{small}Under the learning rate condition $L \eta_t E_L \leq 1/10$ , the coefficient of the negative gradient term is lower-bounded by $1/4$, while the coefficients of the label-deviation term and stochastic-gradient terms are upper-bounded by constants $5/2$ and $3/4$ respectively. Therefore,
\begin{small}
\begin{equation}
\label{eq_th1_16}
    \begin{aligned}
        \mathbb{E} \Big[F\big(w^{t+1} \big) \Big] &\leq F\big(w^{(t)} \big) - \frac{\eta_t E_L}{4} \Big \| \nabla F\big(w^{(t)} \big) \Big \|^2 \\
        &+ \frac{5\eta_t E_L}{2}\Big(g_\text{max}^2H_t + \frac{K\sigma^2}{D^{(t)}}\Big) + \frac{3L \eta_t^2 E_L^2}{4} V_t.
    \end{aligned}
\end{equation}
\end{small}Applying the PL condition to \eqref{eq_th1_16} gives
\begin{small}
\begin{equation}
\label{eq_th1_17}
    \begin{aligned}
        \mathbb{E} \Big[F\big(w^{(t+1)}\big) - F^* \Big] &\leq \big(1-\frac{\mu \eta_t E_L}{2} \big)\Big[F\big(w^{(t)}\big) - F^* \Big] \\
        &+\frac{5\eta_t E_L}{2}\Big(g_\text{max}^2H_t + \frac{K\sigma^2}{D^{(t)}}\Big)+ \frac{3L \eta_t^2 E_L^2}{4} V_t.
    \end{aligned}
\end{equation}
\end{small}Taking total expectations and iterating this recursion over $T$ rounds yields \eqref{eq_theorem_1}, which completes the proof.
\vspace{-6pt}

\section*{Appendix B: \textsc{Lemma 2}}
\begin{lemma}
\label{lemma_local_model_deviation}
    Under the assumptions in Section \ref{sec_prepare}, if the learning rate satisfies $3L^2\eta_t^2 E_L^2 \leq \frac{1}{2}$, for every local iteration $i=0,...,E_L$, the deviation of the local model $w_{k,i}^{(t)}$ from the global model $w^{(t)}$ is bounded by 
    \vspace{-0.15cm}
    \begin{small}
    \begin{equation}
    \label{eq_lemma_2_0}
    \begin{aligned}
        &\sum_{k=1}^K \frac{D_k^{(t)}}{D^{(t)}} \mathbb{E} \Big[\| w_{k,i}^{(t)} -w^{(t)}\|^2 \Big] \leq 6\eta_t^2 E_L^2 \| \nabla F\big(w^{(t)}\big)\|^2 \\ 
        &+ 12\eta_t^2 E_L^2 \Big[ g_\text{max}^2\sum_{k=1}^K \frac{D_k^{(t)}}{D^{(t)}} \big(\delta_k^{(t)} \big)^2 + \frac{K\sigma^2}{D^{(t)}}\Big] + 2\eta_t^2 E_L^2\sum_{k=1}^K \frac{D_k^{(t)}}{D^{(t)}} \frac{\sigma^2}{b_k}.
    \end{aligned}
    \end{equation}
    \end{small}Based on the definition \eqref{eq_definition_H_V}, the average local gradient deviation within round $t$ satisfies
    \vspace{-0.15cm}
    \begin{small}
    \begin{equation}
    \label{eq_lemma_2_1}
    \begin{aligned}
        &\mathbb{E} \Bigg [ \Bigg\| \frac{1}{E_L}\sum_{i=0}^{E_L-1} \sum_{k=1}^K \frac{D_k^{(t)}}{D^{(t)}} \Big[\nabla F_k^{(t)}\big(w_{k,i}^{(t)}\big) - \nabla F_k^{(t)}\big(w^{(t)}\big)\Big] \Bigg\|^2 \Bigg] \\
        &\leq 6L^2\eta_t^2 E_L^2 \big\| \nabla F\big(w^{(t)}\big)\big\|^2+12 L^2\eta_t^2 E_L^2 (g_\text{max}^2H_t + \frac{K\sigma^2}{D^{(t)}} )\\
        &+ 2L^2 \eta_t^2 E_L^2 V_t.
     \end{aligned}
    \end{equation}
    \end{small}
\end{lemma}
\begin{proof}
    According to the local SGD update in \eqref{eq_sgd_update} and the initialization $w_{k,0}^{(t)}=w^{(t)}$, recursively applying \eqref{eq_sgd_update} over the first $i$ local iterations gives
    \vspace{-0.15cm}
    \begin{small}
    \begin{equation}
        w_{k,i}^{(t)} - w^{(t)} = -\eta_t \sum_{l=0}^{i-1} \nabla F_k^{(t)}\big(w_{k,l}^{(t)}; \xi_{k,l}^{(t)}\big).
        \vspace{-0.15cm}
    \end{equation}
    \end{small}Using the inequality we obtain
    \vspace{-0.15cm}
    \begin{small}
    \begin{equation}
    \label{eq_lemma2_2}
        \begin{aligned}
            &\sum_{k=1}^K \frac{D_k^{(t)}}{D^{(t)}} \mathbb{E} \Big[\big\| w_{k,i}^{(t)}-w^{(t)} \big\|^2 \Big] \\
            &\leq \eta_t^2 i \sum_{l=0}^{i-1} \sum_{k=1}^K \frac{D_k^{(t)}}{D^{(t)}} \mathbb{E}\Big[\big\| \nabla F_k^{(t)}\big(w_{k,l}^{(t)};\xi_{k,l}^{(t)}\big) \big \|^2 \Big].
        \end{aligned}
        \vspace{-0.15cm}
    \end{equation}
    \end{small}By conditional unbiasedness and the variance bound, the second moment of the stochastic gradient satisfies
    \begin{small}
    \begin{equation}
    \label{eq_lemma2_4}
        \mathbb{E}\Big[\big \| \nabla F_k^{(t)}\big(w_{k,l}^{(t)};\xi_{k,l}^{(t)}\big)  \big) \big\|^2 \Big] \leq \mathbb{E}\Big[\big \| \nabla F_k^{(t)}\big(w_{k,l}^{(t)}  \big) \big\|^2 \Big] + \frac{\sigma^2}{b_k}.
    \end{equation}
    \end{small}The full local gradient can be decomposed as
    \vspace{-0.15cm}
    \begin{small}
    \begin{equation}
        \begin{aligned}
            \nabla F_k^{(t)}\big(w_{k,l}^{(t)} \big) &= \nabla F\big(w^{(t)} \big) + \big[\nabla F_k^{(t)}\big(w^{(t)}\big) - \nabla F\big(w^{(t)} \big)\big] \\
            &+ \big[\nabla F_k^{(t)}\big(w_{k,l}^{(t)} \big) - \nabla F_k^{(t)}\big(w^{(t)}\big) \big].
        \end{aligned}
        \vspace{-0.15cm}
    \end{equation}
    \end{small}The three terms on the right-hand side respectively represent the global-gradient direction, the gradient deviation caused by label-distribution skew, and the gradient deviation caused by local-model drift. By using $\| a+b+c \|^2 \leq 3\|a\|^2 + 3\|b\|^2 + 3\|c\|^2$, together with Lemma \ref{lemma_gradient_deviation} and the $L$-smoothness, we have
    \vspace{-0.15cm}
    \begin{small}
    \begin{equation}
    \label{eq_lemma2_6}
        \begin{aligned}
            &\sum_{k=1}^K \frac{D_k^{(t)}}{D^{(t)}} \mathbb{E}\Big[\big \| \nabla F_k^{(t)}\big(w_{k,l}^{(t)} \big) \big \|^2 \Big] \leq 3\big\| \nabla F\big(w^{(t)}\big) \big \|^2 + 6g_\text{max}^2 H_t \\
            &+ \frac{6K\sigma^2}{D^{(t)}} + 3L^2 \sum_{k=1}^K\frac{D_k^{(t)}}{D^{(t)}} \mathbb{E}\Big[\big \| w_{k,l}^{(t)} -w^{(t)} \big \|^2 \Big].
        \end{aligned}
        \vspace{-0.15cm}
    \end{equation}
    \end{small}Combining \eqref{eq_lemma2_4} and \eqref{eq_lemma2_6}, we obtain
    \vspace{-0.15cm}
    \begin{small}
    \begin{equation}
    \label{eq_lemma2_7}
        \begin{aligned}
            &\sum_{k=1}^K \frac{D_k^{(t)}}{D^{(t)}} \mathbb{E}\Big[\big \| \nabla F_k^{(t)}\big(w_{k,l}^{(t)}; \xi_{k,l}^{(t)} \big) \big \|^2 \Big] \leq 3\big\| \nabla F\big(w^{(t)}\big) \big \|^2 \\
            &+ 6g_\text{max}^2 H_t + \frac{6K\sigma^2}{D^{(t)}}
            + V_t +  3L^2 \sum_{k=1}^K\frac{D_k^{(t)}}{D^{(t)}} \mathbb{E}\Big[\big \| w_{k,l}^{(t)} -w^{(t)} \big \|^2 \Big].
        \end{aligned}
    \end{equation}
    \end{small}Substituting \eqref{eq_lemma2_7} into \eqref{eq_lemma2_2}, using $i \leq E_L$ and taking the maximum over all local iterations gives
    \vspace{-0.15cm}
    \begin{small}
    \begin{equation}
    \label{eq_lemma2_8}
        \begin{aligned}
            &\max_{0 \leq l \leq E_L} \sum_{k=1}^K \frac{D_k^{(t)}}{D^{(t)}} \mathbb{E} \Big[\big \| w_{k,l}^{(t)} -w^{(t)} \big \|^2 \Big] 
            \leq \eta_t^2E_L^2 \Big[3\big\| \nabla F\big(w^{(t)}\big) \big \|^2 \\
            &+ 3L^2 \max_{0 \leq l \leq E_L} \sum_{k=1}^K \frac{D_k^{(t)}}{D^{(t)}} \mathbb{E} \Big[\big \| w_{k,l}^{(t)} -w^{(t)} \big \|^2 \Big] + 6g_\text{max}^2 H_t \\
            &+ \frac{6K\sigma^2}{D^{(t)}} + V_t.
        \end{aligned}
        \vspace{-0.15cm}
    \end{equation}
    \end{small}Rearranging \eqref{eq_lemma2_8} yields
    \vspace{-0.15cm}
    \begin{small}
    \begin{equation}
    \label{eq_lemma2_9}
        \begin{aligned}
            &\max_{0 \leq l \leq E_L} \sum_{k=1}^K \frac{D_k^{(t)}}{D^{(t)}} \mathbb{E}\Big[\big \| w_{k,l}^{(t)} -w^{(t)} \big \|^2 \Big] \\
            &\leq \frac{\eta_t^2E_L^2}{1-3L^2\eta_t^2E_L^2} \Big[3\big\| \nabla F\big(w^{(t)}\big) \big \|^2 + 6g_\text{max}^2 H_t + \frac{6K\sigma^2}{D^{(t)}} + V_t \Big].
        \end{aligned}
    \end{equation}
    \end{small}When the learning rate satisfies $3L^2\eta_t^2 E_L^2 \leq \frac{1}{2}$, \eqref{eq_lemma2_9} yields \eqref{eq_lemma_2_0} for every $0 \leq i \leq E_L$. By Jensen’s inequality and \(L\)-smoothness, the left-hand side of \eqref{eq_lemma_2_1} is bounded by
    \begin{small}
        \begin{equation}
            \begin{aligned}
                \frac{L^2}{E_L} \sum_{i=0}^{E_L-1} \sum_{k=1}^{K} \frac{D_k^{(t)}}{D^{(t)}} \mathbb{E}\Big[\Big \| w_{k,i}^{(t)} - w^{(t)} \Big \|^2 \Big].
            \end{aligned}
        \end{equation}
    \end{small}Averaging the bound in \eqref{eq_lemma_2_0} over $i=0,...,E_L-1$ and multiplying by $L^2$ yields \eqref{eq_lemma_2_1}, which completes the proof.
    \vspace{-16pt}

\end{proof}

\bibliographystyle{IEEEtran}

\par\vspace{-15pt}
\bibliography{reference}

\end{document}